\documentclass{aa}  

\usepackage{graphicx}
\usepackage{txfonts}
\usepackage[table]{xcolor}
\usepackage{placeins}
\begin{document}

   \title{Probing pebbles with the first ALMA Band 1 image of the HD~163296 protoplanetary disc}

   \subtitle{}
   \authorrunning{J. M. Miley et al. } 
   \author{James M. Miley 
          \inst{1,2,3,4,5},
          Elizabeth Artur de la Villarmois\inst{4,5,6}, 
          Miguel C\'arcamo \inst{7, 2}, 
          Sebastian P\'erez \inst{1,2,3},\newline 
          Anibal Sierra \inst{8},
          John Ilee \inst{9},
          \and
          Miguel Vioque \inst{10} 
          } 

   \institute{
   Departamento de Física, Universidad de Santiago de Chile, Av. Victor Jara 3659, Santiago, Chile 
   \and Millennium Nucleus on Young Exoplanets and their Moons (YEMS), Chile 
   \and Center for Interdisciplinary Research in Astrophysics and Space Exploration (CIRAS), Universidad de Santiago, Santiago, Chile
   \and Joint ALMA Observatory, Alonso de Córdova 3107, Vitacura, Santiago, Chile
   \and European Southern Observatory, Alonso de Córdova 3107, Vitacura, Santiago, Chile
   \and Instituto de Astrofísica, Pontificia Universidad Católica de Chile, Av. Vicuña Mackenna 4860, 7820436 Macul, Santiago, Chile
   \and  Departamento de Ingeniería
Informática, Universidad de Santiago de Chile, Av. Victor Jara 3659, Santiago, Chile 
   \and Universidad Nacional Autónoma de México, Instituto de Astronomía, A.P. 70-264, 04510, Ciudad de México, México
   \and School of Physics and Astronomy, University of Leeds, Leeds, LS2 9JT, UK
   \and European Southern Observatory, Karl-Schwarzschild-Str. 2, 85748 Garching bei München, Germany
   }

   \date{}

  \abstract
   {ALMA Band 1 receivers are now installed and functional on all antennas in the 12m array. In this paper, we present the first ALMA Band 1 image of a protoplanetary disc. This is the first time that this widely recognized circumstellar disc has been imaged at 6.6~mm with ALMA. }
   {With these observations, we demonstrate ALMA's ability to detect and spatially resolve the emission from pebbles (grain sizes $>$1~mm) that reside in the circumstellar disc of the intermediate-mass star HD~163296. The accumulation and growth of large solid particles are key steps in the core accretion method. Thus, by identifying these processes in protoplanetary discs, we can improve our understanding of exoplanet formation. At longer wavelengths, we can trace the thermal emission from larger pebbles and, thus, Band 1 observations offer critical information to tests of planet formation mechanisms. }
   {Using ALMA observations at $\lambda=$6.6~mm we constructed the images via two methods: the first using the traditional \textsc{tclean} implementation of the H\"ogbom algorithm and the second using the maximum-entropy method via gpuvmem. We used this new, long wavelength data to extract a radial brightness profile through a non-parametric modelling of the visibilities to investigate substructure in the disc.  We employed archival, multi-wavelength observations of HD~163296 to derive the spectral indices and to place constraints on the properties of the underlying dust population. We also investigated signs of non-thermal emission from inner regions of the disc.}
   {With both the \textsc{tclean} and maximum-entropy imaging methods, we re-detected two rings in the outer disc found at $\approx$67 and 100 au, which had previously been identified in ALMA observations at shorter wavelengths, but have so far eluded imaging with the VLA. The inner regions remain unresolved, showing evidence of a non-thermal emission contribution. We recovered tentative 6.6 mm emission from the crescent at 55 au, at the amplitude expected from its emission at higher frequencies.
   The spectral index radial profile rises with the separation from the star and displays local minima at the positions of the rings, consistent with the accumulation of pebbles in dust traps.
   We find that the best fit to multi-wavelength radial brightness profiles in HD~163296, consisting of the new Band 1 observations and archival multi-wavelength data, is achieved with DSHARP dust opacities. We also find that steeper grain size distributions ($q= 3.0-3.5$) are preferred, as compared to shallower values ($q=2.5$), with $a_{max} \approx 0.1 - 1$ cm through the ring region and a total dust mass of 1.7–2.5 M$_J$. Excluding the 6.6 mm point from the fit widens the credible interval on log $a_{max}$ by 50 per cent and removes the ability to reject q = 2.5, demonstrating the specific leverage that Band 1 adds. }
   {We demonstrated that 6.6~mm observations with ALMA at a moderate angular resolution (0.2$", \approx$~20~au at the distance of HD~163296) are capable of detecting radial substructures in the outer disc. ALMA Band 1 observations have great potential for investigating the pebble distribution in the solid component of protoplanetary discs.
 }


   \maketitle

\section{Introduction}

\label{sec:intro}

ALMA observations of protoplanetary discs have revolutionised our understanding of the formation of new worlds around the stars outside of the Solar System. The detection and characterisation of density substructures within the solid component of protoplanetary discs has been one of the most important results in this regard. Local accumulations of dust in the disc are manifested in the shape of annular rings \citep{Long2018GapsRegion,Huang2018TheSubstructures}, crescents \citep{vanderMarel2013ADisk,Casassus2013FlowsGap}, or spirals \citep{Perez2016SpiralDisk}.
Disc substructures indicate to observers that local disc material has been spatially concentrated, which can encourage grain growth \citep{Birnstiel2009DustDisks,Pinilla2012,Dullemond2018}. It further indicates that the emitting material has evaded being accreted onto the host star \citep{Hartmann2016AccretionStars} or dispersed through a disc wind \citep{Pascucci2023TheDisks}, or some other process \citep{Alexander2014TheDisks, Winter2022TheDiscs}. By retaining disc material over Myr scales, the timescales over which dust grains can grow are extended, which, in turn, extends the time over which planets can be formed within the protoplanetary disc before it disperses. The detection and analysis of the nature of density substructures in the dust component of protoplanetary discs thereby offers researchers an avenue to assess how planet formation is proceeding in individual systems.

To establish the extent to which grain growth to larger sizes has been successfully achieved in individual discs, we can relate the variation in the measured flux as a function of the observing wavelength to the spectral behaviour of dust opacity. A common approach is to model the size distribution of dust grains in a protoplanetary disc as a power law expressed as $dn/da \propto a^{-p}$, where $a$ is the radius of a solid grain, and the $p$ index describes the slope of the distribution \citep{Draine2006OnDisks}. In the ISM, there is a characteristic value of $p$=3.5 \citep{Mathis1977}, which can be reached through a collisional cascade with constant impact velocities and a constant material strength \citep{Dohnanyi1969CollisionalDebris}. Dust grain indices similar to this are also derived from observations of the more evolved debris disc stage \citep{Lohne2020RelatingWavelengths}. Shallower indices occur in protoplanetary discs where radial drift begins to dominate over fragmentation, leading to $p\approx$2.5 \citep{Birnstiel2018TheModel}. From the derived distribution, we can model the emission from dust grains in a protoplanetary disc and constrain key disc properties such as dust temperature, surface density, and the maximum grain size \citep{Beckwith1990AObjects,Testi2014,Tazzari2016MultiwavelengthDisks,Carrasco-Gonzalez2019TheObservations}. When such a derivation is made, it is important to consider the effects of scattering, which can lower the observed spectral index \citep{Miyake1993EffectsStars,Sierra2017DustVortices,Zhu2019OneScattering,Liu2019TheSelf-scattering}. In addition to the effect of scattering, a high optical depth can obstruct an accurate characterisation of the underlying dust population. Lower spectral index values have been obtained in protoplanetary discs where the emission is optically thick \citep{Ricci2010DustWavelengths, Ricci2012}; however, in these cases, the spectral index reflects the Planck function in the Rayleigh-Jeans regime of $\approx$ 2, rather than the grain size distribution. This is a prevalent issue in sub-mm observations of protoplanetary discs, but it can potentially be avoided at longer wavelengths of $\lambda_{\rm obs}\geq$~1 mm.

Large grains, which will be defined in this work as grains with sizes above $\sim$1~mm, are often referred to as `pebbles' \citep{Natta2006DustEvolution,Brauer2007} and contain a significant proportion of the overall dust disc mass relative to the smaller grains, which conversely contribute a large proportion of the surface area of the disc. Unlike the micron sized grains that dominate optical and infrared observations, pebbles are less strongly coupled to gas in the discs, and so they settle to the cool disc midplane \citep{Dullemond2004TheDisks}, where planets are expected to form. Identifying local accumulations of pebbles in discs alerts us to sites in the disc where it is hypothesised that planet formation could be seeded, such as in dust trapping vortices \citep{vanderMarel2013ADisk}, annular rings \citep{Dullemond2018}, or dead zones \citep{Dzyurkevich2010TrappingSimulations}. 
To trace these larger grains, we must carry out observations in the wavelength range where the emission is most efficient; for grain sizes in the range $100\mu$m$  ~<~a~<~1$cm , this is at $\lambda_{\rm obs} \approx 2\pi a$ \citep{DAlessio2001AccretionGrowth}. Tracing pebbles in the disc enables study of how the dust evolves in protoplanetary discs \citep[see for example analysis of discs in the Lupus star forming region by][]{Tazzari2021TheRegion}. This characterisation directly informs our understanding of ongoing planet formation in exoplanetary systems. Large pebbles play a crucial role in the growth of dust into planetary cores \citep[e.g.][]{Lambrechts2014,Ida2016TheFormulation, Bitsch2018Pebble-isolationGiants} and in the delivery of volatiles to the inner disc, which impacts the composition of planets that form there \citep[e.g.][]{Zhang2015EVIDENCEDISK,Booth2017,Schneider2021HowPlanets}. Angularly resolved observations make it possible to carry out such an analysis as function of the radial separation from the star \citep[e.g.][]{Perez2012CONSTRAINTSDISK,Perez2014,Guidi2016}, so that we may begin to assess how individual mechanisms influence this process; for example, we can examine how radial drift and grain growth are balanced at different radial positions within the protoplanetary disc. 

The major impediment that has thus far prevented such a characterisation of large grains in protoplanetary discs is that the luminosity of thermally emitting dust in protoplanetary discs follows the Planck function, and at millimetre wavelengths the Rayleigh Jeans approximation holds. As a result, the specific intensity we observe decreases strongly with observing wavelength according to its spectral index $\alpha$, where $I_\nu \propto \nu^{\alpha}$. This means that observations made at longer wavelength are more likely to be optically thin, which benefits attempts to constrain the density of emitting particles in the disc. However, such observations require much longer integration times; for example, a 0.1~mJy flux measured at Band 6 can be detected in just 58 seconds by ALMA. Assuming the typical spectral index found in Class II protoplanetary discs of 2.3 \citep{Andrews2018DustDisks,Bito2025GrainIndices}, at Band 1 frequencies the same source would have a flux of 5~$\mu$Jy and would require 2.5 hours of integration for a similar antenna configuration. This is likely an optimistic estimate as protoplanetary disc spectral indices have mostly been calculated with a combination of ALMA Bands 7, 6, and 3, whereas the mm slope from thermal dust emission alone in Band 1 is likely closer to $\approx$3. As a result, only the most sensitive facilities such as ALMA can detect the emission from larger grains in protoplanetary discs whilst simultaneously resolving density substructures spatially.

In this work, we consider the latest step forward in the quest to detect and characterise the pebbles in protoplanetary discs. Investigating the growth of large dust grains in protoplanetary discs was one of the prominent science goals identified when considering the implementation of Band 1 receivers on ALMA \citep{DiFrancesco2013TheALMA}. An ideal laboratory for such an investigation is the environment of Herbig Ae star HD~163296, which hosts one of the most famous protoplanetary discs in the sky. 

HD 163296 has been a touchstone for protoplanetary disc research for almost three decades. Some of the earliest millimetre aperture-synthesis observations of a Herbig Ae disc were made towards this source by \citet{Mannings1997ASystems}. The disc of HD~163296 has been observed with all the major mm interferometers, including the SMA and the Plateau de Bure Interferometer \citep{Isella2007AstrophysicsKinematics}. It was also among the first discs to be observed with ALMA. \citet{DeGregorio-Monsalvo2013UnveilingObservations} were able to spatially resolve the vertical structure of the Keplerian gas disc, tracing its flared upper and lower CO emitting surfaces. They found the millimetre continuum to be both radially more compact and vertically thinner than the gas, providing evidence for the settling of large grains towards the cool disc midplane.

The ringed nature of the dust disc was first revealed by \citet{Isella2016}, and later characterised in detail by the DSHARP survey. These ground-breaking, high-resolution observations revealed a combination of dust substructures which included the now iconic rings and gaps \citep{Huang2018TheSubstructures}. The widths and depths of these gaps have been used to estimate the masses of the putative embedded planets responsible for them, with \citet{Zhang2018TheInterpretation} estimating that planets of between $\approx$ 0.07 -- 4.5 M$_{\rm J}$ could be carving the observed gaps at 10, 48 and 86~au, with the exact masses dependent upon which gap is considered and the level of turbulence that is assumed in the disc midplane. In addition to rings, crescent-shaped asymmetric features were also identified; one in the very inner disc at around 4~au and another situated within a dust gap at 55~au \citep{Isella2018TheDisk}. However, we know that every observed gap is not necessarily carved by a planet. For example, a migrating planet can cause multiple rings \citep{Meru2019IsRings,Nazari2019RevealingObservations} and it may be the case that there are more than one orbiting body present. \citet{Liu2018NewSimulations} reproduced the observed gap system with a small number of roughly half-Jupiter-mass planets, while simultaneously inferring a radially varying disc viscosity. Observational limits on turbulent velocities in the outer disc were placed by \citet{Flaherty2015WEAKOBSERVATIONS,Flaherty2017+}. These limits were found to be at the level of a few per cent of the local sound speed, that is, comfortably below the values expected from fully developed magnetorotational turbulence. This leaves HD~163296 as one of the best characterised protoplanetary discs in terms of both gas and dust.

Combining a wide range of mm and sub-mm observations from ALMA and the VLA, \citet{Guidi2022DistributionStudy} demonstrated how the observed substructures in HD~163296 vary with observing wavelength, due to a combination of optical depth effects and differences in the density distribution as a function of grain size. This is because the influence of some of the fundamental physical mechanisms that dictate disc evolution depends strongly on grain size, such as radial drift \citep{Weidenschilling1977AerodynamicsNebula} and dust trapping \citep{Pinilla2012}. In a similar analysis \citet{Sierra2021MoleculesEmission} commented on how the Stokes number is limited to lower values at the position of rings in the disc and that it could be that turbulent fragmentation in the outer rings tends to limit the maximum size to which grains can grow. The best way to check this hypothesis is with long-wavelength ALMA observations \citep{Carrasco-Gonzalez2019TheObservations,Liu2024FormingDisk, Painter2025DetailedTaurus}.

In this work, we report the first ALMA Band 1 observations that were made towards a protoplanetary disc in late 2023. To scrutinise the apparent density substructures, we employed an imaging procedure using the traditional \textsc{tclean} method as well as a maximum-entropy method using \textsc{gpuvmem} \citep{Carcamo2018Multi-GPUAstronomy}. Using archival observations with the most similar angular resolution to the new data, we applied a multi-wavelength analysis to constrain the properties of the underlying dust distribution through the observed spectral index of the emission. This work is aimed at demonstrating the utility of Band 1 observations in the field of planet formation.

\section{Observations \& data calibration}
\label{sec:ObsRed}
\subsection{ALMA observations}

\begin{table*}[]
\caption{Observing log of the Band 1 observations towards HD~163296}
\begin{tabular}{|c|c|c|c|c|c|c|}
\hline
uid & PWV (mm) & Observation & Observation & Number of & Bandpass \& & Phase \\
(uid\_\_\_A002\_ ...) & (median, st dev.) & start date & length (mins) & antennas & flux calibrator & calibrator \\ \hline
X10ceb22\_X8b62 & 1.3, 0.1 & 2023-09-18 22:56:12 UT & 61 & 30 & J1924-2914 & J1755-2232 \\
X10e492f\_X2532 & 3.9,0.2 & 2023-10-16 20:08:11 UT & 33 & 33 & J1924-2914 & J1751-1950 \\
X10e492f\_X29c5 & 3.6, 0.1 & 2023-10-16 20:52:15 UT & 102 & 31 & J1924-2914 & J1751-1950 \\
X10e492f\_Xad6a & 4.8, 0.1 & 2023-10-17 22:02:17 UT & 92 & 31 & J1924-2914 & J1755-2232 \\
X10e8a11\_X250 & 4.4, 0.2 & 2023-10-21 18:53:22 UT & 94 & 31 & J1924-2914 & J1743-1658 \\
X10e8a11\_Xbe5 & 5.4,0.2 & 2023-10-21 21:45:45 UT & 92 & 33 & J1924-2914 & J1755-2232 \\
X10e9b60\_Xaab & 2.9,0.4 & 2023-10-23 22:33:21 UT & 92 & 31 & J1924-2914 & J1755-2232 \\
X10e9b60\_X901d & 1.3,0.3 & 2023-10-24 18:04:17 UT & 92 & 30 & J1924-2914 & J1755-2232 \\
X10f3768\_Xa8a1 & 4.2, 0.2 & 2023-11-07 21:47:12 UT & 93 & 38 & J1924-2914 & J1755-2232 \\
X10f3768\_Xe67f & 4.9, 0.1 & 2023-11-08 17:29:46 UT & 105 & 39 & J1924-2914 & J1751-1950 \\
X10f3768\_Xeea2 & 4.0, 0.2 & 2023-11-08 19:48:33 UT & 95 & 40 & J1924-2914 & J1755-2232 \\
X10fdea7\_X45f7 & 2.4, 0.2 & 2023-11-23 19:08:09 UT & 92 & 37 & J1924-2914 & J1755-2232 \\ \hline
\end{tabular}
\label{tab:obs_log}
\end{table*}

\begin{figure}
    \centering

    \includegraphics[width=0.98\linewidth]{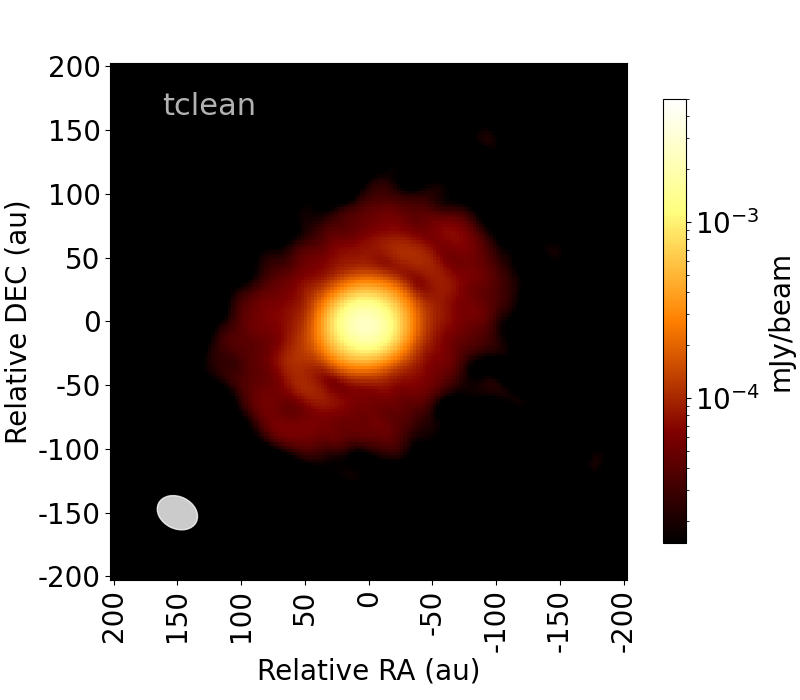}

    \includegraphics[width=0.98\linewidth]{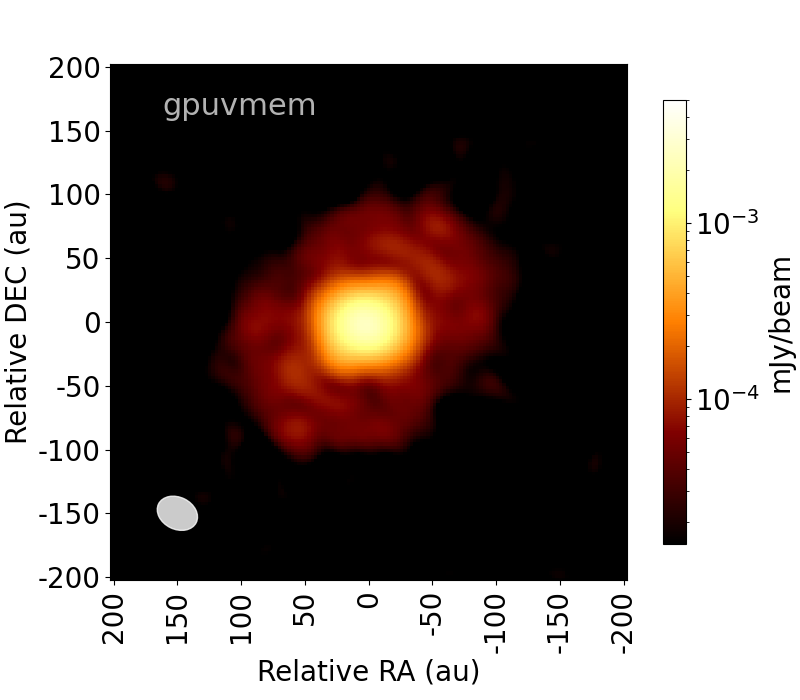}

    \includegraphics[width=0.9\linewidth]{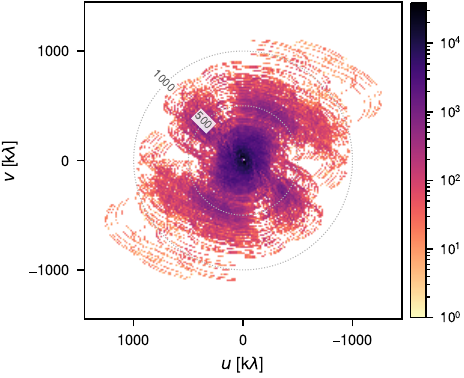}
    \caption{\textbf{Top:} Continuum image of the Band 1 observations constructed with \textsc{tclean} using briggs weighting with robust = 0.5. \textbf{Middle:} \textsc{gpuvmem} image, which uses the entropy parameter $\lambda_e$=0.0001. The synthesising beam is indicated in the bottom left corner of the image. \textbf{Bottom:}  Fourier space sampled by the dataset that results from the concatenated dataset comprised of all successful executions of the ALMA Band 1 observations taken towards HD~163296.}
    \label{fig:cont_only}
\end{figure}

These observations were obtained as part of observatory project 2022.A.00035.S \footnote{https://almascience.eso.org/alma-data/observatory-projects}. A total integration time on source of 459 minutes, with a median PWV of 1.27~mm. The observations were taken during the transition from configuration 8 to configuration 9 between 18 September and 23 November 2023. They lack support from a more compact configuration, which would improve coverage on shorter baselines, as ordinarily advised when planning observations with ALMA \citep{Cortes2025ALMAHandbook}. The minimum baseline length employed was 45~m and the maximum was 8.5~km. The resultant uv-coverage of the combined observations is displayed at the bottom of Figure \ref{fig:cont_only}.

The correlator was set up to include five spectral windows, three of which were dedicated to continuum observations with a total bandwidth of 1875 MHz, comprised of 3840 channels of width 488.281 kHz. These were placed with central frequencies at 42996 MHz, 44995 MHz and 46995 MHz. Two spectral windows were placed over spectral lines of the molecules CS and H$_{2}$CO, these were comprised of 1920 channels of 61.035kHz ($\sim$0.75~km~s$^{-1}$), giving a total width of 117MHz, placed on the line transition frequencies of 48.99 and 48.28 GHz, respectively.

The data were calibrated using the ALMA pipeline with scripts provided with the release of the data. The individual executions were aligned by fitting a 2d Gaussian to images created from each execution and taking the peak of emission to be co-spatial with the stellar position, which is a good approximation for the angular resolution of the data we employed \citep[but we note the central asymmetries identified by][]{Isella2018TheDisk}. All executions were aligned to a common direction of J2000 17h56m21.275s -21d57m22.808s, which is the mean position determined from the observations that achieve the highest angular resolution (execs 1, 9 and 12). The variation in fitted position between executions was negligible, with a standard deviation of 1.9 mas in RA$\times \rm cos( Dec)$ and 1.8 mas in Declination. The shifts were applied to the visibilities with the CASA task \textsc{phaseshift}, while the field directions are relabelled to the common phase centre with \textsc{fixplanets}, prior to concatenation. Table \ref{tab:obs_log} provides details of the individual executions, all of which passed quality assurance, using fewer antennas than are typically required for ALMA observations to pass quality assurance; this is because in this period, Band 1 receivers were still being installed on individual antennas. Each observation was checked by inspecting the deprojected visibilities and imaging the individual executions before concatenation of the dataset to ensure data quality.  
Due to the nature of the DDT program, observations were taken using very similar antenna configurations over a relatively short period of time as mentioned above. Ideally the uv sampling of the observations would be improved by the addition of supporting observations in a different antenna configuration that were taken at a different time of the year. The angular resolution achieved in our fiducial image (as shown in Figure \ref{fig:cont_only}) is 0$\farcs$31 $\times$ 0.24$\farcs$, 64$^{\circ}$, and the rms measured in the image is 4.5$\mu$Jy/beam.

Self-calibration was applied to the combined dataset in which frequencies of known molecular lines were flagged, this comprised three rounds of phase-only calibration and finding solutions that were averaged over all spectral windows. The shortest solution interval of 75s resulted in a modest improvement in S/N of $\approx$ 5\%. Amplitude self-calibration was then applied with an infinite solution interval to produce continuum images. To conserve flux, non-amplitude corrected visibilities are used in Fourier-plane analysis. The results of self-calibration were then applied to measurement sets containing the spectral lines covered by the observing setup. When attempting to construct images of the spectral line data, we removed the continuum contribution by fitting a first-order polynomial to the entire spectral range before subtracting this from the data using the CASA task \textsc{uvcontsub}.

A multi-wavelength analysis wields more power to constrain properties of the dust disc than a monochromatic one, and so we select from the ALMA archive observations of HD~163296 that can be used for spectral index calculations.
We identified suitable projects by searching for those that achieved an angular resolution similar to that of our new Band 1 observations. This ensured that continuum images can be produced at all frequencies with an identical synthesising beam, enabling direct comparisons between observed structures. With this criteria, we selected observations that spanned a physically useful range of frequencies; specifically, observations in Band 3 that would probe the optically thin regime of dust emission, and observations in Band 7 to provide a long lever-arm for spectral index calculations. 

Band 7 observations were taken as part of project 2015.1.00616.S (PI: C. Pinte) first presented in \citet{Dent2019SubmillimetreSystem}. We re-reduced this data, applying six rounds of phase-only selfcal, ending with a solution interval of 15s, which achieved an increase in signal to noise ratio (S/N) of a factor 2.3, with the final S/N reaching 690. The native angular resolution using natural weighting is $0\farcs20\times0\farcs18, 79^{\circ}$, and the representative wavelength is 0.9~mm. 

We also used Band 3 observations from project 2016.1.01086.S (PI: A Isella), as described in \citet{Guidi2022DistributionStudy}. The two sidebands were treated as independent measurements, rather than averaged, because across the 11.8 per cent fractional separation between them the disc emission is not flat. The upper sideband is brighter than the lower by 38 per cent integrated over the disc, corresponding to a spectral index of 2.7, and the difference grows from 30 per cent within 25~au to 45 per cent beyond 120~au. This is the dust spectrum resolved within the band and not a calibration offset, which would be independent of radius. \citet{Guidi2022DistributionStudy} likewise self-calibrated the two sidebands separately for this reason. The initial synthesised beam size achieved with natural weighting is $0\farcs14\times0\farcs11, 69.1^{\circ}$.

Finally, we also used Band6, high-resolution observations from project 2016.1.00484.L as presented in \citet{Andrews2018DustDisks} and \citet{Isella2018TheDisk} to provide a precise map of known substructures in the protoplanetary disc. The continuum image is accessed from the DSHARP\footnote{https://almascience.eso.org/almadata/lp/DSHARP/} data release and achieves an angular resolution of 0$\farcs048 \times 0\farcs038$, 82$^{\circ}$.

\subsection{Image reconstruction}

To analyse the first Band 1 imaging of a protoplanetary disc we adopted two complementary methods of image reconstruction to verify our results by reproducing them with independent methods of building the image model. We adopted this approach to acknowledge the fact that the ALMABand1 observations presented here were collected using only a single array configuration and for only a fraction of the requested time. This means that the image fidelity is limited compared to a scenario in which observations were also made in complementary ALMA antenna configurations that could increase angular resolution through additional longer baseline observations, or to improve sensitivity on more extended scales and provide better short-space sampling with additional shorter baseline observations. We note however that the impact of our uv coverage is expected primarily on total-flux recovery of any very extended component and the thermal noise on short baselines rather than on spatially resolving the known ring or gap structure. With these considerations in mind, we went on to assess the ability of current image reconstruction techniques with the currently available uv-sampling.

\subsubsection{tclean algorithm}
\label{sec:tclean}

Firstly, traditional image reconstruction was carried out using the \textsc{CASA} task tclean. For the Band 1 imaging, we explored different visibility weighting schemes to achieve a balance between angular resolution and sensitivity to the faint, long-wavelength emission. In the top panel of Figure \ref{fig:cont_only}, we show our fiducial image, achieved with Briggs weighting and robust=0.5 and a hogbom deconvolver \citep{Hogbom1974ApertureBaselines}, iterating until a threshold that is equal to the noise in the image, measured at $5\mu$Jy/beam. Properties of this image are extracted and discussed in the following section. 

To calculate the spectral index of emission from the disc, we required multi-wavelength imaging of equal angular resolution at each wavelength. We used visibility weighting and apply a uv-taper to achieve a common beam size of 0$\farcs21\times0\farcs$21. For the Band 1 dataset this is achieved through a Briggs weighting with a robust=-0.5 in addition to applying a uv-taper of 0$\farcs16\times0\farcs05 , 165^{\circ}$. The CASA task \textsc{imsmooth} was then applied to ensure identical beam dimensions. For the Band 7 dataset, the image used for spectral index calculation was constructed with a circular synthesising beam of FWHM=$0\farcs$21 by applying a Gaussian taper to the weights of the uv data with the shape (0$\farcs10, 0\farcs02, 169^{\circ}$), then using a Gaussian kernel to smooth the beam to circularity with \textsc{imsmooth}. For the Band 3 images at 2.9mm and 3.3mm, the beam size was achieved by applying a uv-taper of $0\farcs09\times0\farcs17 , 86.7^{\circ}$ when using a Briggs weighting with robust=1.0 and then smoothing the beam to circularity. Although the final synthesised beams were matched in FWHM, the per-band weighting and tapering schemes differ, so the dirty-beam sidelobe levels and the effective RMS noise ended up varying between frequencies. We therefore restricted the spectral-index fitting to pixels where emission exceeds the local noise in all four images (Section \ref{sec:spec_index}).

\subsubsection{\textsc{gpuvmem} for the maximum entropy method}
\label{sec:gpuvmem}

In addition to traditional imaging with tclean, we also carried out an image reconstruction procedure with \textsc{gpuvmem} for each of the datasets observed at independent wavelengths. \textsc{gpuvmem} is a maximum entropy method for image reconstruction which solves a non-linear optimisation problem with an entropy regularisation term \citep{Carcamo2018Multi-GPUAstronomy} and has been used to investigate the physical conditions in protoplanetary discs \citep{Perez2019DustRing,Casassus2022TheSearches, Arce-Tord2023Radio-continuum44,Casassus2023AzimuthalObservations}. As explained in depth by \citet{Carcamo2018Multi-GPUAstronomy}, \textsc{gpuvmem} minimises the objective function via

\begin{equation}
    \Phi(I, V^o; \lambda_e, G) = \frac{1}{2} \sum_k \left| \frac{V_k^m(I) - V_k^o}{\sigma_k} \right|^2 + \lambda_e \sum_i \frac{I_i}{G} \log \frac{I_i}{G},
    \label{eqn:gpuvmem_obj}
\end{equation}

\noindent where $I$ is the model image, $I_{i}$ its brightness in pixel $i$, $V^{o}_{k}$ the $k$th observed visibility, $V^{m}_{k}(I)$ the corresponding visibility of the model image, and $\sigma_{k}$ the uncertainty on that measurement, with the sum running over all sampled visibilities. The first term on the right-hand side is the $\chi^{2}$. The second is the entropy regularisation, in which $G$ is the quantisation scale, the smallest distinguishable variation in signal, subject to $I_{i} \geq G$, and $\lambda_{e}$ is the penalisation factor setting the weight given to that regularisation relative to the $\chi^{2}$. Equation~\ref{eqn:entropy_eq2} expresses the same objective function in the compact form of

\begin{equation}
    \Phi(I, V^o; \lambda_e, G) = \chi^2(V^o, I) - \lambda_e S(I; G),
    \label{eqn:entropy_eq2}
\end{equation}

\noindent where $S(I;G) = -\sum_{i} (I_{i}/G)\log(I_{i}/G)$ is the entropy of the image, so that minimising $\Phi$ simultaneously minimises the $\chi^{2}$ and maximises the entropy. A larger $\lambda_{e}$ therefore weights the regularisation more heavily and returns a smoother image, whereas $\lambda_{e} \rightarrow 0$ recovers the maximum-likelihood solution. \textsc{gpuvmem} can be optimised through this entropy hyperparameter, $\lambda_{e}$, which acts as a smoothing prior. A strong smoothing prior results in a smoother image whilst a weaker prior produces an image more similar to the model. For the \textsc{gpuvmem} image presented in the bottom panel of Figure \ref{fig:cont_only}, $\lambda_{e}$=0.0001 was used. We verified the reconstruction was insensitive to this choice: varying $\lambda_{e}$ between $10^{-4}$ and $10^{-1}$ changes the deprojected radial profile by less than one per cent within $1\arcsec$ for $\lambda_{e} \leq 10^{-3}$, altering the ring-to-gap contrasts by less than 8 per cent over the full range.

Maximum entropy methods of image reconstruction can achieve sub-beam angular resolution and can be run unsupervised without a mask or noise threshold. \textsc{gpuvmem} can be used to replace the model creation step in \textsc{tclean} imaging (i.e. the role performed by the hogbom algorithm in our \textsc{tclean} imaging). For a direct comparison with \textsc{tclean} images, we computed the restored images by convolving the model image with a residual map as is done in traditional imaging. The residual map does depend on visibility weighting, we show in Figure \ref{fig:gpuvmem_entropy0.0001} how this choice affects the final image. The image in Figure \ref{fig:cont_only} is convolved with a restoring beam (calculated using briggs weighting and robust=0.5) and then summed with a residual image to facilitate a direct comparison with the tclean, hogbom image. With \textsc{gpuvmem}, there is the possibility to specify the spectral index of the emission when constructing the image model; in this work, we assumed a flat spectrum to avoid introducing biases to the multi-wavelength analysis, effectively ignoring any intra-band spectral index that exists and assuming each observation to be a single frequency point.

\section{Results}

\subsection{Continuum images}
\label{subsec:cont_ims}

Figure \ref{fig:cont_only} shows the first 6.6~mm continuum images of HD~163296 from ALMA observations. The image in the top panel was constructed using \textsc{tclean} in CASA and uses Briggs weighting with robust=0.5, achieving a synthesised beam of 0.31$\arcsec\times0.24\arcsec$, 64$^\circ$. The rms measured in the image is 4.5~$\mu$Jy/beam. We measure the size and flux of the observed emission using a curve-of-growth method \citep[as applied, for example, in the AGE-PRO large programme][]{Trapman2025TheMaps}, for which we adopted a position angle of 133.3$^\circ$ and inclination of 46.7$^\circ$ to remain consistent with \citet{Andrews2018TheOverview}. The radius at which 90\% of the flux of the disc is enclosed, R$_{90}$, was measured to be ${1.15_{-0.02}^{+0.03}}\arcsec$ ($\approx $120~au). This is over twice as large as the R$_{68}$ value of 0.53${_{-0.02}^{+0.02}}\arcsec$ ($\approx $55~au), indicating that there is an extended tail of fainter emission in the outer disc, as can also be seen in Figure \ref{fig:cont_only}. The flux measured within the R$_{90}$ radius is 6.2$\pm$0.1 mJy, the curve-of-growth total reached 6.9$\pm$0.1 mJy. The peak flux measured in the image is 2.6 mJy/beam, found at the stellar position. 
There is good visual agreement between the \textsc{tclean} image and the \textsc{gpuvmem} images in Figure \ref{fig:cont_only}, which have each been created from the same dataset. The measured properties are marginally different; the disc in the \textsc{gpuvmem} image is slightly more extended, with the R$_{90}$ measured at ${1.28_{-0.05}^{+0.07}}\arcsec$, and R$_{68}$ at 0.62${_{-0.02}^{+0.02}}\arcsec$. The integrated flux is measured to be slightly greater at 7.2$\pm$0.1 mJy. For this particular dataset, \textsc{gpuvmem} may be more sensitive to the fainter emission in the disc in outer regions. 

The emission in the \textsc{gpuvmem} image is more clumpy and less azimuthally symmetric compared to tclean. Aside from this, many of the same features are recovered by the two images and their radial intensity profiles (Figure \ref{fig:rad_profs}) are similar, in particular the ring/gap contrast reproduced in the \textsc{gpuvmem} model image shown in the first column of Fig. \ref{fig:gpuvmem_entropy0.0001}. Both images identify increases of emission at the known position of rings in the disc. In addition both show 6.6~mm emission at the position of the asymmetric crescent detected by Band 6 observations \citep{Isella2018TheDisk}, located to the South East of the star at $\approx55$au. In later sections we investigate whether this feature can be interpreted as a long wavelength analogue to the asymmetric feature first identified by \citet{Isella2018TheDisk}, which remains spatially unresolved in these images.

A key outcome from the Band 1 imaging of HD~163296 is the re-detection of previously identified dust sub-structures in the disc, namely, the outer rings at $\approx$67, 100 au, and emission from the position of the asymmetric crescent. Emission from the thermally emitting dust at 6.6~mm is faint, and so to confidently detect these features in images using both of the image reconstruction methods considered here, is very encouraging news for the study of protoplanetary discs using ALMA's longest wavelengths. 
The dust traps maintaining the rings 67~au and 100~au are clearly strong; they efficiently trap even pebbled-sized particles at large separation from the central star. These detections demonstrate that Band 1 observations of the outer regions of protoplanetary discs have the potential to identify strong dust traps, where planetesimals can form \citep{Xu2022DustDisks}, potentially seeding exoKuiper belts \citep{Matra2025REsolvedREASONS}, and influence the delivery of volatiles towards the inner disc \citep{Gasman2025MINDS:Disc}.

\subsection{Molecular line (non-)detections}

The observational setup covers two molecular lines, CS 1$-$0
and o$-$H$_{2}$CO $4_{1,3}-4_{1,4}$. The physical properties of the targeted molecular transitions are listed in Table~\ref{table:molecules}, together with the rms values of the spectral cubes. These transitions are not detected
in this dataset and upper limits were calculated at a 3$\sigma$
level. For this, the intensity was integrated over a velocity range of 5~km/s \citep{LeGal2021MoleculesMolecules}, obtaining a $\sigma$ value of 1.9 mJy/beam km/s, and an upper limit of 5.7 mJy/beam km/s (3$\sigma$) for CS and H$_2$CO. $\sigma$ has been measured empirically over emission free regions.

\begin{table}
    \caption{Spectral setup and molecular transition parameters. }
    \centering
    \begin{tabular}{c||cc}
    \hline\hline
    Molecule & CS & o--H$_{2}$CO \\
    \hline
    Transition & 1-0   & 4$_{1,3}$-4$_{1,4}$\\
    Frequency (GHz) & 48.9909   & 48.2845 \\
    \textit{E$_\mathrm{up}$} (K) & 2.4 & 47.9 \\
    \textit{A$_{ij}$} (s$^{-1}$) & 1.7~$\times$~10$^{-6}$ & 3.6~$\times$~10$^{-7}$ \\
    \textit{n$_\mathrm{crit}$} (cm$^{-3}$) & 6.5~$\times$~10$^{4}$   & 4.5~$\times$~10$^{3}$ \\
    rms (mJy~beam$^{-1}$~channel$^{-1}$) & 0.9   & 0.9  \\
    $\sigma$ (mJy beam$^{-1}$ km s$^{-1}$) & 1.9 & 1.9 \\
    \hline\hline    
    \end{tabular}
    \tablefoot{The channel width is 0.75~km~s$^{-1}$. Values taken from the CDMS database \citep{Muller2001AstronomyCDMS}}
    \label{table:molecules}
\end{table}

\citet{LeGal2021MoleculesMolecules} detected the CS 2$-$1 transition in ALMA Band 3 with an estimated peak intensity of 19.5 mJy/beam~km/s in a 0$\farcs$49~$\times$~0$\farcs$49 beam. Measured in a beam size of 0$\farcs$31~$\times$~0$\farcs$24, the CS 2$-$1 peak intensity would be 1.87 mJy/beam~km/s assuming a homogeneous distribution. Employing the non-LTE radiative transfer model RADEX \citep{vanderTak2007ASpectra} and using physical parameters derived by \citet{LeGal2021MoleculesMolecules}, the CS column density = 8~$\times$~10$^{12}$~cm$^{-2}$, kinetic temperature = 20~K, H$_{2}$ number density = 10$^{8}$~cm$^{-3}$, and line width = 5 km~s$^{-1}$, the CS 2$-$1 Band3 transition is $\sim$3 times brighter than the CS 1$-$0 Band1 transition. Therefore, a peak intensity of 0.62 mJy/beam~km/s is expected for CS 1$-$0, which is lower than the upper limit of 5.7 mJy/beam~km/s. To detect the CS 1$-$ 0 transition towards HD~163296, more sensitive observations are needed. Finally, following the same 
analysis as for CS, RADEX models predict that the o--H$_2$CO 4$_{1,3}$--4$_{1,4}$ line is $\sim$10 times weaker than the CS 1$-$0 one, requiring even more sensitive observations.

\subsection{Unresolved flux component and free-free contribution}
\label{sec:freefree}

\begin{figure} 
    \centering
    \includegraphics[width=0.98\linewidth]{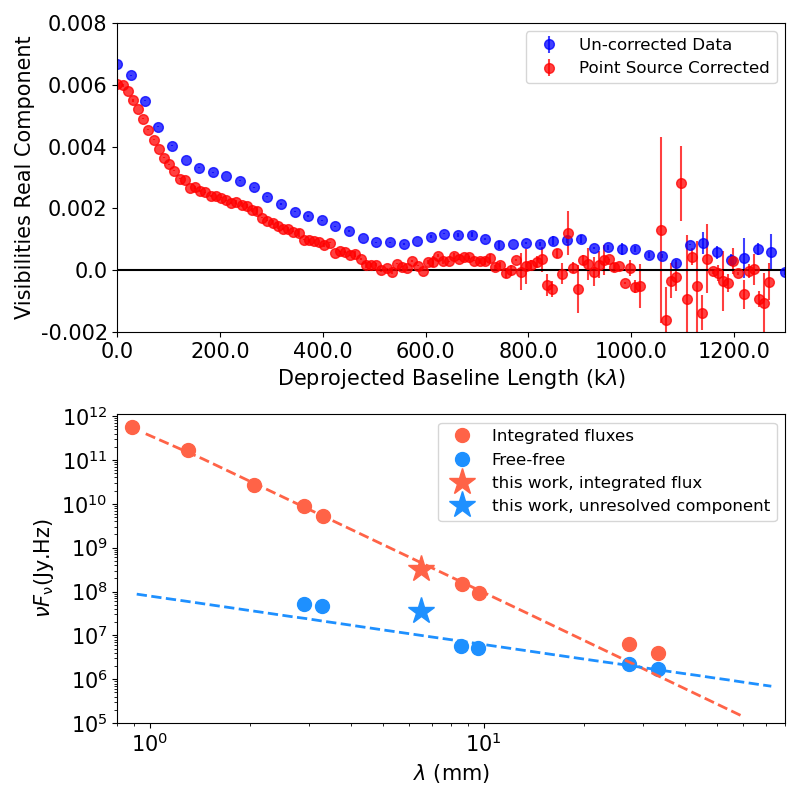}
    \caption{\textbf{Top: }Real component of the visibilities against deprojected baseline length, an offset from y=0 of the uncorrected data at long baseline length indicates an unresolved component. \textbf{Bottom:} SED of HD~163296 at mm wavelengths comparing thermal and non-thermal contributions to the measured flux, archival flux points are from \citet{Guidi2022DistributionStudy}.}
    \label{fig:freefree}
\end{figure}

Upon inspection of the observed visibilities, we noticed that there was likely a contribution from unresolved emission close to the star. This can be identified as a flux offset from 0 at long baselines when the real component of the observed visibilities is plotted as a function of baseline length. Figure \ref{fig:freefree} shows these visibilities before and after a correction is made. A constant offset such as this represents emission from an unresolved point source, and it can have implications for attempts to fit models in Fourier space, such as producing spurious features \citep[as discussed in][]{Jennings2022AAu}. To correct for this we find the average offset measured on the longest baselines (i.e. $\geq$ 1000 k$\lambda$). In this range, we find an offset of 0.87$\pm$0.06 mJy. We then subtract a delta function with this amplitude from the measurement set using the CASA task \textsc{uvsub}, which mimics an unresolved point source and manifests as a constant offset in the visibility vs. deprojected baseline plots, before running any further analysis on the visibilities. The effect of this subtraction is shown in Figure \ref{fig:freefree}. We note that we did not correct the data before reconstructing images using \textsc{tclean} or \textsc{gpuvmem}. 

\begin{figure}
    \centering
    \includegraphics[width=0.9\linewidth]{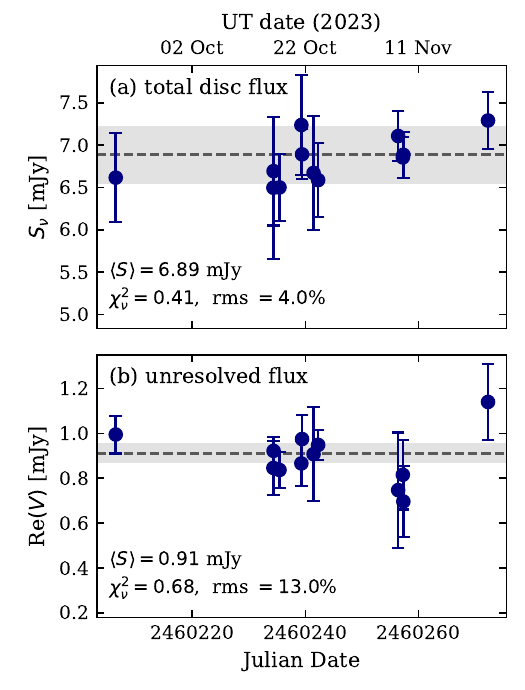}
    \caption{Per-execution flux of HD 163296 at 6.6 mm, measured in the visibility domain, against Julian date; the upper axis gives the corresponding UT date. \textbf{(a)} Total disc flux of each execution, obtained by extrapolating its deprojected visibility profile below 60 k$\lambda$ to zero spacing. \textbf{(b)} Flux unresolved within the synthesised beam, taken as the weighted mean of the real part of the visibilities on baselines longer than 688 k$\lambda$, corresponding to angular scales smaller than $0\farcs3$. In each panel the dashed line marks the weighted mean of the twelve measurements and the shaded band marks the $\pm5$ per cent absolute flux-scale accuracy of ALMA about that mean.}
    \label{fig:variability}
\end{figure}

Contributions to the continuum from free-free emission processes have been detected in ALMA observations of HD~163296 previously. At $\lambda_{obs}=$6.6~mm, we are approaching the regime where free-free emission becomes a significant contribution. Our fit to the visibilities finds a flux corresponding to the central component of 0.87$\pm$0.06 mJy, which is large compared to those obtained by \citet{Guidi2022DistributionStudy} where high resolution ALMA observations of HD~163296 were studied for signatures of free-free emission, as well as coarse-resolution VLA observations at longer wavelength. The maximum deprojected baseline in the data presented here is $\approx 1300 $k$\lambda$, whereas the fitting in \citet{Guidi2022DistributionStudy} begins at 3000 k$\lambda$ for all except the longest wavelength data, which are the 3~cm observations from VLA. The high angular resolution data are better suited to distinguishing between the emission at short separation from the star and free-free emission from a central point source. We can estimate the expected contribution at 6.6~mm by using the fit to the contamination from non-dust emission as a function of wavelength made by \citet{Guidi2022DistributionStudy}. This predicts an unresolved contribution of $\approx$0.2mJy, which is approximately 25\% of the total offset we calculate. The unresolved contribution to the Band 1 data presented here is therefore likely to be a combination of the low-level free-free emission identified by \citet{Guidi2022DistributionStudy} plus unresolved thermal emission from inner features of the dust disc previously identified at shorter wavelength \citep{Huang2018TheSubstructures,Isella2018TheDisk,Guidi2022DistributionStudy}.
Very-high-resolution observations could perhaps distinguish the known inner structures of the disc at $\approx$10~au to distinguish it from free-free emission originating at the star. However, we note that this combination of sensitivity and angular resolution at $\lambda_{\rm obs}$=6.6~mm will require a very long integration time on source.

Thermal emission from dust is highly unlikely to vary on the timescales spanned by our observations, whereas free-free emission associated with an ionised wind or with stellar activity certainly can. The twelve executions listed in Table~\ref{tab:obs_log} span 18 September to 23 November 2023, and we therefore use them to test whether either the disc as a whole or its unresolved component varied over that period. Rather than measure fluxes from images where the synthesised beams differ between executions, we instead work directly with the visibilities. Each execution is characterised by two quantities: its total flux, obtained by extrapolating the deprojected visibility profile below 60 k$\lambda$ to zero spacing, and its unresolved flux, taken as the weighted mean of the real part of the visibilities on baselines longer than 688 k$\lambda$, corresponding to angular scales smaller than $0\farcs3$, that is the emission unresolved by the synthesised beam in \textsc{tclean} images. Non-amplitude-corrected visibilities are used throughout, since amplitude self-calibration normalises each execution to a common flux scale and would remove the signal that we seek.

The visibility weights of these data do not describe the scatter actually present, as is commonly found for archival ALMA observations \citep[e.g.][]{Zawadzki2023RegularizedDisks}, and we therefore rescale them before use. The rescaling factor is measured from $\mathrm{Im}(V)$, which for a source at the phase centre contains no flux and so provides a model-independent estimate of the noise. We take the median over 24 logarithmically spaced baseline bins of the factor by which $w\,[\mathrm{Im}(V)-\mu]^{2}$ departs from unity, binning so that any residual asymmetric structure divides out rather than inflating the result. The weights require a factor 1.635, identical to within 0.2 per cent across all twelve executions. 
Even after this rescaling, the dispersion of $\mathrm{Re}(V)$ on baselines longer than 688~k$\lambda$ exceeds the formal error $(\sum w)^{-1/2}$ by a further factor of 1.4 in every execution, because residual atmospheric phase noise contributes most, which the weights cannot describe. For each execution, we therefore adopted the larger of the formal error and the standard error of the weighted mean computed from the observed dispersion, $\left[\sum w (x-\bar{x})^{2} / (n_{\rm eff}-1)\sum w\right]^{1/2}$ with $n_{\rm eff} = (\sum w)^{2}/\sum w^{2}$; on these baselines it is always the latter. Relative to the delivered weights this inflates the uncertainty on the unresolved flux by a factor of 2.3.

To these results, we added  a 3 per cent execution-to-execution flux-calibration term in quadrature, reflecting the relative flux calibration accuracy achievable for ALMA for individual observations \citep{Francis2020OnWindows}. The absolute flux-scale uncertainty is common to all twelve executions, which share a calibrator and its catalogue model. Thus, it shifts them together without contributing to the scatter between them.

The results are shown in Figure~\ref{fig:variability}. The total flux, in the upper panel, is $6.89\pm0.41$ mJy per execution, consistent with the value recovered from the image in Sect.~\ref{subsec:cont_ims} and constant across the two months: its scatter of 0.27 mJy is smaller than the 0.41 mJy uncertainty of an individual measurement, and a constant describes the twelve values well ($\chi^2 = 4.5$ for 11 degrees of freedom, $p = 0.95$). Error bars in Figure~\ref{fig:variability} combine the thermal uncertainty, evaluated after rescaling the visibility weights so that they describe the observed scatter, with a 3 per cent execution-to-execution flux calibration term.

The unresolved flux, in the lower panel, is $0.91\pm0.11$ mJy and ranges from 0.70 to 1.14 mJy, scattering more visibly than the total. This scatter is not, however, significant, at 0.12 mJy it is no larger than the 0.11 mJy uncertainty on the individual measurements, so a constant remains an acceptable description of the twelve values ($\chi^2 = 7.5$ for 11 degrees of freedom, $p = 0.76$), and the maximum-likelihood intrinsic variability is zero. The larger scatter of the lower panel relative to the upper one may only reflect the smaller number of visibilities available beyond 688 k$\lambda$ in any single execution, and not a change in the source. We emphasise that this conclusion rests on the uncertainties having been estimated from the data themselves: had we adopted the nominal visibility weights, which underestimate the scatter on these baselines by a factor of $\approx2.3$, the same measurements would have appeared to vary at high significance. No single execution deviates from the mean by more than 1.5$\sigma$ in either quantity. 
Assuming Gaussian fluctuations about a constant mean, and marginalising over that mean with a flat prior on the intrinsic fractional variability, the 95 per cent upper limits on the intrinsic rms variability are 5 per cent for the total flux and 13 per cent for the unresolved emission. 
A single execution differing from the mean by more than 18 and 38$\%$ respectively would have been detected at 3$\sigma$. 

Therefore, we find no evidence that the disc or its unresolved component had varied on timescales of a few weeks to two months. This does not exclude a free-free contribution, since free-free emission need not be variable, but it does place a limit of roughly 13$\%$ on any variability of the unresolved emission over this period, and it means that the unresolved component can be treated as constant at the precision relevant to the spectral index analysis of Sect.~\ref{sec:spec_index}.

Non-thermal emission from protoplanetary discs is not yet well understood, mainly because it emits most strongly at longer wavelengths where the thermal emission from the disc itself becomes very quiet. Nevertheless, at ALMA's longest wavelengths and in VLA observations, its presence has been detected. \citet{Rota2024CorrelationDisks} carry out an analysis of transition disc using multi-wavelength observations from various facilities made towards Class II objects. From their sample, 10 out of 11 targets exhibit central emission from at, or close to, the stellar position, which are interpreted to be associated with free-free emission originating from an ionised jet or disk wind. In the outer disc however, the measured spectral indices are consistent with dust growth as has been seen in other protoplanetary discs. 
For example \citet{Guidi2022DistributionStudy} find that the non-thermal contribution in HD~163296 at $\approx$ 3~mm is only $\sim$1\% of total flux, and so perhaps can be considered negligible, but beyond this point non-thermal emission becomes a significant contribution. A more extreme case is seen in LkCa15, where the estimated free-free emission in the inner compact region is 81\% \citep{Sierra2025HighLkCa15}.
It remains hard to successfully detect, however; in a monitoring campaign of T Tauri stars in Lupus and Chamaeleon at radio wavelengths, \citet{Ubach2017RadioDiscs} found that most of their targets displayed variable emission even at 7~mm. In their study, the authors interpret this as evidence that multiple emission mechanisms must be taking place in young T Tauris, and warn that a single-epoch detection has very limited power in determining which processes are contributing in any one system, and to what extent. Some protoplanetary discs have been observed to exhibit flares or variability at mm-wavelengths, which is often interpreted as a short-term increase in non-thermal emission due to the acceleration of electrons along field lines close to the star. This might occur as a result of the dynamo process in the star related to sunspots \citep{Parker1955THEFIELD,Heyvaerts1977ANPHENOMENON}, or it could be due to the interaction of field lines during a close passage of binary partners \citep{Massi2008InteractingStreamers}. No evidence of a close-in binary companion is detected through Gaia astrometric analysis \citep{Vioque2026AstrometricDiscs}. But variability at mm wavelengths has recently been detected in both young stellar objects and stars hosting more evolved debris discs \citep{Lovell2024SMA283572,Burton2025TheALMA,Miley2025TheDisk}. By leveraging the positive spectral index slope of non-thermal emission, Band 1 observations could offer a gateway to more detailed study of these systems, leading to a better understanding of magnetic fields in the vicinity of circumstellar discs. In summary, in the specific case of HD~163296, we find evidence for a non-thermal contribution to the flux in inner regions, but to precisely quantify this contribution we require high resolution observations that can distinguish it from unresolved thermal emission. 

\section{Analysis and discussion}

\subsection{Radial intensity profiles}
\label{sec:rad_prof}

\begin{figure}[b]
    \centering
    \includegraphics[width=0.98\linewidth]{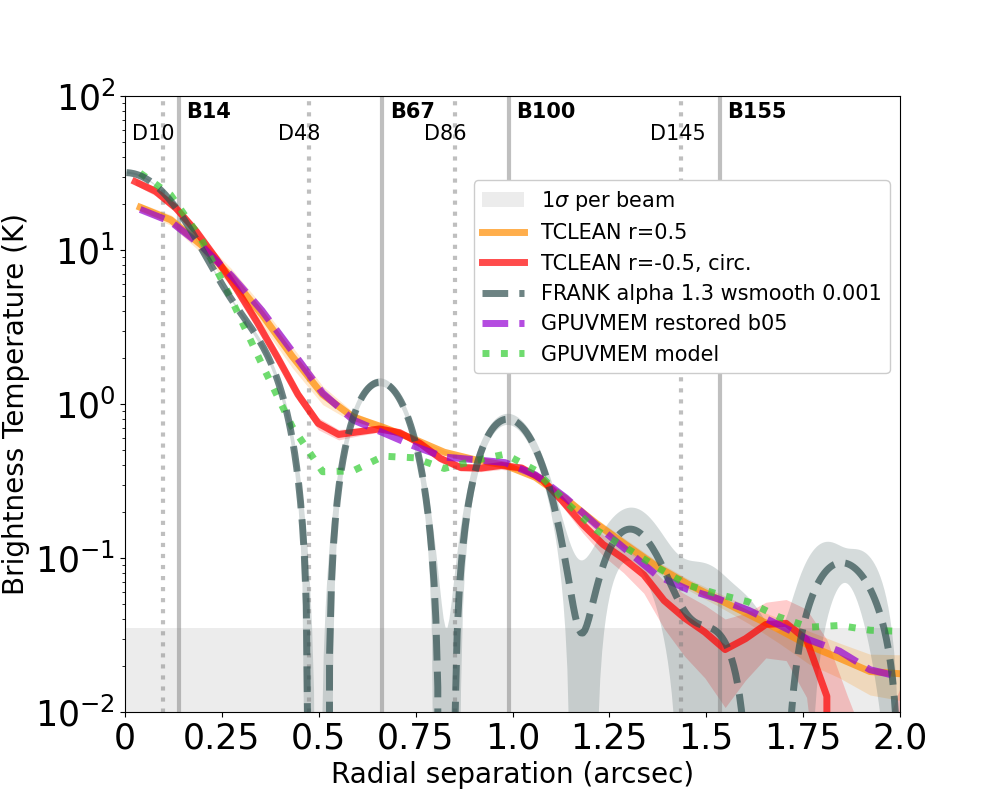}
    \caption{Comparison of radial intensity profiles of the data products analysed in this work. Also labelled: Nomenclature of \citet{Huang2018TheSubstructures} for describing the various rings (B) and gaps (D) in HD~163296, which is adopted in this work. The shaded bands show the $\pm \sigma$ uncertainty on the azimuthal mean, computed as the azimuthal standard deviation in each radial bin divided by the square root of the number of independent beams. The grey region along the bottom shades $1\times \sigma$ as measured from the Band 1 image (0.035 K).} 
    \label{fig:rad_profs}
\end{figure}

In Figure \ref{fig:rad_profs}, we present the radial profiles extracted from the \textsc{tclean} and \textsc{gpuvmem} images, compared with the profile extracted from the uvplane using \textsc{frank} (with \textsc{frank} hyperparameters $\alpha=1.3$ and w$_{\rm smooth}$=0.001). To deproject the emission, we adopted the inclination and position angle of \citet[][]{Andrews2018TheOverview}. An additional radial profile is plotted that was extracted from a \textsc{tclean} image constructed with robust=-0.5 and a circularised beam, which is utilised in spectral index calculations as described in Section \ref{sec:spec_index}, these radial profiles are analysed in the following Section. For the uvplane results, we run a grid of \textsc{frank} models setting the hyperparameters of $\alpha$ to [1.1,1.2,1.3] and wsmooth to [10$^{-1}$, 10$^{-2}$, 10$^{-3}$, 10$^{-4}$]. We use the lognormal fitting class, with 400 co-location points and an outer radius of 2$\farcs$2. We adopted the fit using alpha=1.1, wsmooth=0.001, which recovers annular features consistent with observed data and does not introduce spurious rings at large radial distance. 

Various dust substructures in HD~163296 have been precisely characterised using high resolution Band 6 data from the DSHARP survey \citep{Huang2018TheSubstructures,Isella2018TheDisk}, for this analysis we adopted the ring/gap labelling convention of \citet{Huang2018TheSubstructures} as indicated in Figure \ref{fig:rad_profs}. First, we obtained the radial profiles by azimuthally averaging the emission in images constructed using \textsc{tclean}. We varied the weighting schemes in image reconstruction by choosing different values of the Briggs robust parameter \citep{Briggs1995HighSources}. We found an appropriate trade-off between  angular resolution and sensitivity with robust = -0.5 for this dataset. In Figure \ref{fig:rad_profs} the profile corresponding to robust=-0.5 recovers rings and gaps with a higher contrast compared to the other \textsc{tclean} profiles. To study lower-S/N regions, such as the outer regions of the disc, the improved sensitivity of the robust=0.5 result is very useful; for this reason, we used it to calculate the R$_{90}$ and R$_{68}$ values we  report here.

Another way to maximise the spatial precision when we uncover dust substructures is to carry out analysis in the Fourier plane. Shown in Figure \ref{fig:rad_profs} is a radial profile retrieved by the visibility fitting code \textsc{frank}, which can enable analysis with sub-resolution precision by fitting the visibilities directly \citep{Jennings2020FRANKENSTEIN:Process}. The \textsc{frank} profile recovers the same radial brightness increases as seen in the \textsc{tclean} images. The position of peaks in the \textsc{frank} profile agree exactly with the positions of the rings B67 and B100 identified by \citet{Huang2018TheSubstructures} at 1.3~mm that were interpreted to arise from strong dust traps. This agreement between the obtained radial profiles confirms that the dust traps at these locations are strong enough to trap even the large pebbles traced by observations with $\lambda_{\rm obs}=6.6$mm, preventing their inward radial drift.
In addition to providing increased angular precision, visibility fitting can recover faint annular structures in the outer regions of protoplanetary discs as demonstrated in TW Hya by \citet{Ilee2022UnveilingObservations}. In Figure \ref{fig:rad_profs}, the \textsc{frank} profile finds a tentative ring at around 1$\farcs$3, whilst in the mm image (Figure \ref{fig:cont_only}), emission of at least 3$\times \sigma_{rms}$ emission extends to a separation of $\approx 1\farcs2$. Averaged azimuthally, this feature is detected at ~3$\sigma$ per radial bin, whereas the profile beyond ~1$\farcs$7 falls to ~1$\sigma$ and is consistent with the noise.  
The feature persists with variation of the \textsc{frank} hyperparameters. This outer ring is located close to the gap D145 and ring B155, which \citet{Huang2018TheSubstructures} note shows tentative signs of being a multiple gap-ring structure, but from our Band 1 data this signal corresponds to a very low brightness temperature of $\leq$0.1K. There is no evidence of a gap or ring at this location in the radial profile obtained from the robust=0.5 \textsc{tclean} image. With the current data at 6.6~mm we can report a tentative detection of this outer ring, but we cannot confirm whether the structure is a single ring, or a double ring similar to that seen in high-resolution observations of HD~169142 \citep{Perez2019DustRing}.

\subsection{Testing for 6.6~mm emission from the crescent}
\label{sec:crescent}
 
A crescent-shaped asymmetry was identified within a gap of the HD~163296 dust disc at $R\approx55$\,au \citep{Isella2018TheDisk}. The 6.6~mm image shows tentative signs of excess emission at its position, but at the angular resolution of these data it is unclear whether this is a real counterpart or an artefact of a coarser beam. Here we test whether the 6.6~mm data contain robust evidence for emission from the crescent; a detection might indicate that grains have grown to pebble sizes within a dust-trapping vortex.

A coarse comparison of radial profiles extracted in $\pm45^{\circ}$ wedges about the SE and NW major axis gives no hemispheric asymmetry at 6.6~mm as the two profiles agree to within $\sim1.5\sigma$ at every radius. This is, however, a sensitivity limit rather than a clear demonstration of axisymmetry. The same method applied to our matched-beam images at Bands 3 and 7 recovers a coherent $10-20\%$ asymmetry dominated by the crescent, and averaging over a $90^{\circ}$ wedge dilutes the corresponding 6.6~mm signature below the noise in these profiles. A targeted test is therefore required, and we construct two control images from the Band~6 map of \citet{Isella2018TheDisk}, in which the crescent is best resolved.
 
\begin{figure*}
\centering
\includegraphics[width=\linewidth]{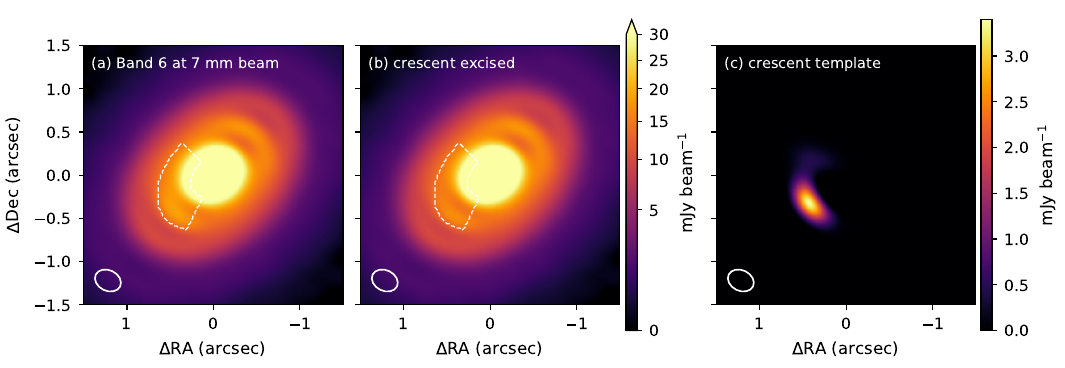}
\caption{Construction of the control images used to test for 6.6~mm emission
from the crescent. (a) The Band~6 image of \citet{Isella2018TheDisk}
convolved to the 6.6~mm synthesised beam ($0\farcs31\times0\farcs24$, shown
bottom left). (b) Image after the crescent has been excised, replacing the wedge marked by the dashed line. (c) The difference of the two, showing the empirical template of the crescent alone.}
\label{fig:controls}
\end{figure*}

The first control image (Figure \ref{fig:controls}a) is the Band~6 map convolved to the 6.6~mm synthesised beam ($0\farcs31\times0\farcs24$) and regridded onto the 6.6~mm pixel grid, conserving total flux to better than 0.1 per cent. The second (Figure \ref{fig:controls}b) removes the crescent from the Band~6 map by replacing a wedge centred on its position (deprojected radii 0.30--0.75\arcsec, $\pm55\degr$ about the crescent position angle) with the azimuthal median at each radius. 
The difference between the two is an empirical template of the crescent as seen through the 6.6~mm beam, which we construct as a single resolved peak at deprojected radius $0\farcs54$ and position angle $\approx$127\degr\ with an azimuthal FWHM of $\approx$50\degr ((Figure \ref{fig:controls}c)). Throughout we adopted $i=46.7\degr$, ${\rm PA}=133.3\degr$ and $d=103.7$~pc.
 
\begin{figure*}
\centering
\includegraphics[width=\linewidth]{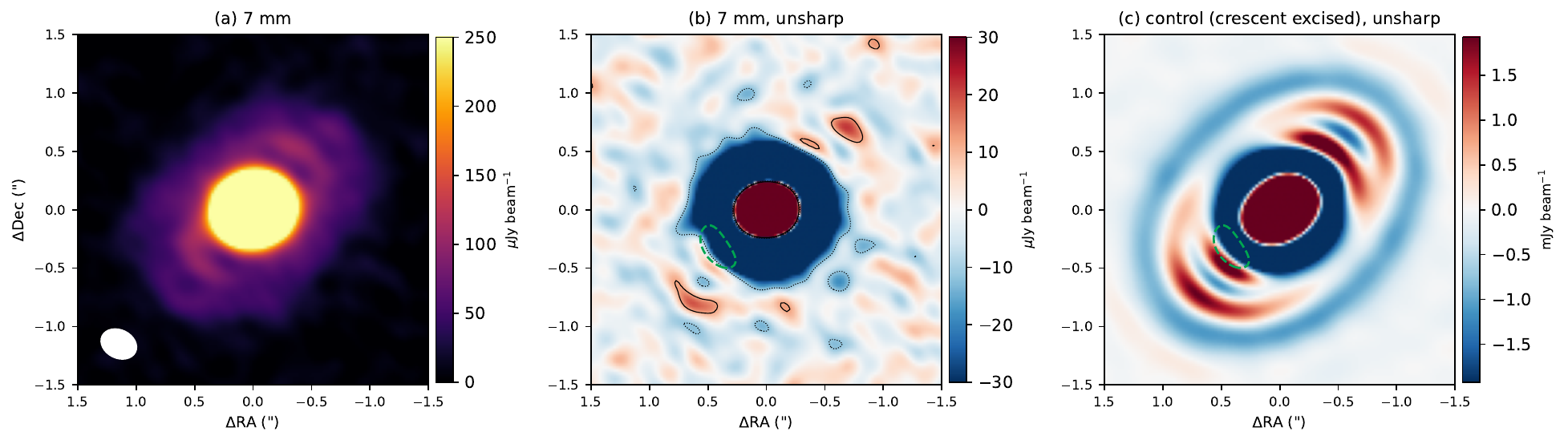}
\caption{Unsharp-masking test. (a) 6.6~mm image, with the colour scale saturated at 250\,$\mu$Jy\,beam$^{-1}$ to show the faint outer structure; the filled ellipse shows the synthesised beam. 
(b) Same image after unsharp masking, $I-I\ast G$, with a Gaussian kernel of FWHM $0\farcs41$; solid (dotted) black contours mark $+3\sigma$ ($-3\sigma$), where $\sigma=3.8\,\mu$Jy\,beam$^{-1}$ is measured in blank sky. (c) Same filter applied to the crescent-excised control. In (b) and (c) the dashed green ellipse marks the half-peak locus of the crescent template. The bright inner ellipse and surrounding dark annulus are the filter's response to the bright inner disc and are reproduced in the control. The colour scales of (b) and (c) differ because the control retains the Band~6 flux scale.}
\label{fig:unsharp}
\end{figure*}

As a first check ,we applied unsharp masking \citep[e.g.][]{Perez2016SpiralDisk, Meru2017OnDisk} to the 6.6~mm image and to the controls. Every feature recovered at $\geq3\sigma$ in the masked 6.6~mm image (Figure \ref{fig:unsharp}b) is also present in the masked rings-only control (Figure \ref{fig:unsharp}c). The arcs seen in the gap region are produced by the partially blended B67 and B100 rings passing through the coarse beam, and the masked image therefore requires no structure beyond the substructure already known from DSHARP. Unsharp masking alone, however, cannot decide whether the crescent contributes, this test shows that the expected signal lies well below the artefacts the filter introduces.
 
\begin{figure*}
\centering
\includegraphics[width=\linewidth]{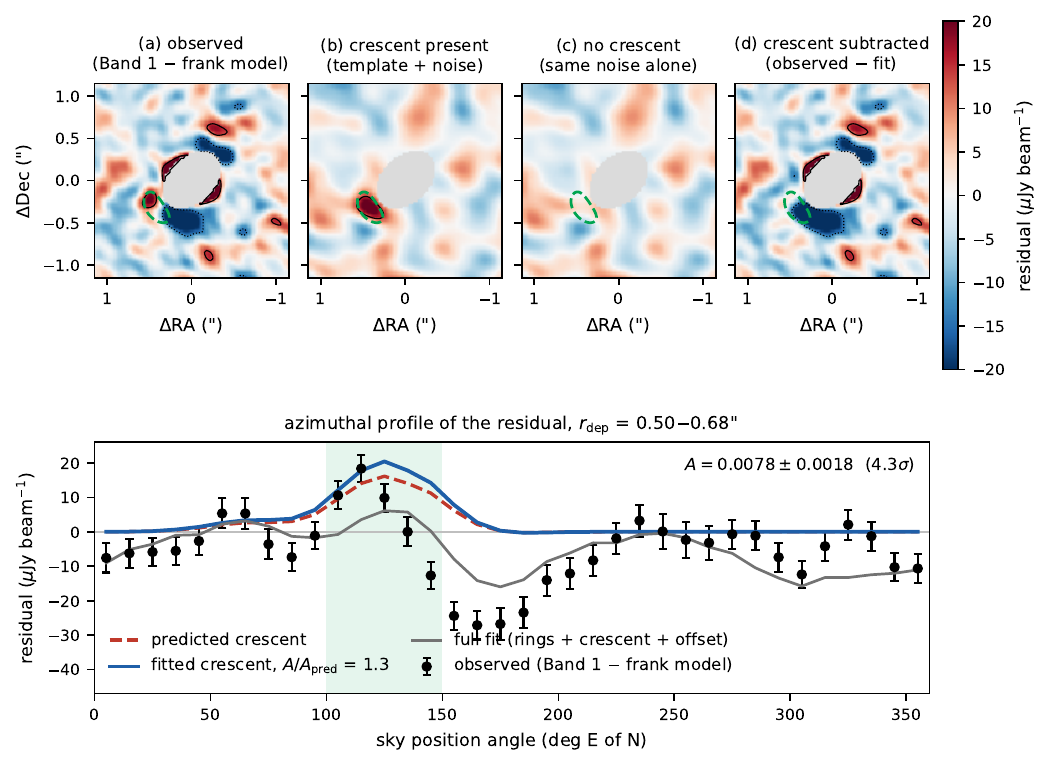}
\caption{Test for 6.6~mm emission from the crescent, after subtraction of the beam-convolved \textsc{frank} axisymmetric model.
\textbf{(a)}~Observed residual.
\textbf{(b)}~Prediction if the crescent is present: the Band~6 template, scaled by the local dust spectral energy distribution, added to synthetic beam-correlated noise matched to the image rms.
\textbf{(c)}~Prediction if it is absent, the same noise alone.
\textbf{(d)}~Observed residual after subtracting the fitted crescent. Maps share a colour scale of $\pm20\,\mu$Jy\,beam$^{-1}$; the dashed green ellipse is the half-peak contour of the template, solid (dotted) contours mark $+3\sigma$ ($-3\sigma$), and the central $r_{\rm dep}<0\farcs4$, dominated by the unresolved component, is masked.
\textbf{(e)}~Azimuthal profile in the annulus $r_{\rm dep}=0.50$--$0.68\arcsec$: observed (black, with per-bin uncertainties correlated on the ${\approx}30\degr$ beam scale), predicted crescent (red dashed), fitted crescent (blue, $A=0.0078\pm0.0018$, $4.3\sigma$), and the full fitted model $s\,T_{\rm rings}+A\,T_{\rm cres}+c$ (grey). The shaded band marks the azimuthal FWHM of the template.}
\label{fig:residual}
\end{figure*}

To search for the crescent quantitatively we subtract an axisymmetric model of the disc, the \textsc{frank} fit to the 6.6~mm visibilities swept in azimuth and convolved with the synthesised beam so that beam smearing is forward-modelled. Figure~\ref{fig:residual} compares the resulting residual map (panel~a) with the predictions for a present (panel~b) and an absent (panel~c) crescent. A localised feature of $+18\,\mu$Jy\,beam$^{-1}$, exceeding $3\sigma$, appears at the radius and position angle of the template; it is reproduced in the crescent-present prediction, absent from the crescent-free one, and removed by subtracting the fitted crescent (panel~d). Fitting the azimuthal profile in the annulus $r_{\rm dep}=0.50$--$0.68''$ as $R(\phi)=s\,T_{\rm rings}(\phi)+A\,T_{\rm cres}(\phi)+c$, where $T_{\rm cres}$ is the crescent-only template and $T_{\rm rings}$ absorbs artefacts common to both controls, we recover $A/A_{\rm pred}=1.3$ at $4.3\sigma$ against ${\sim}300$ synthetic beam-correlated noise maps passed through the identical pipeline. 
Here $A_{\rm pred}=0.0062$ is the amplitude expected if the crescent scales with the local ring emission between bands, a 6.6~mm peak of $16\,\mu$Jy\,beam$^{-1}$ or $3.5\times$ the image rms, so the predicted signal lies close to the detection limit of these data. The excess peaks at ${\rm PA}\approx115\degr$, close to the template's $127\degr$, but is narrower, falling to zero by $135\degr$ where the template is still near its peak (panel~e), meaning that the agreement is in position and amplitude rather than in detailed azimuthal shape.

Two structures in the residual map are reproduced by neither prediction: arcs bordering the masked centre, which are the response to the partially blended B67 and B100 rings passing through the coarse beam, and a $-25\,\mu$Jy\,beam$^{-1}$ trough along the south-eastern major axis (${\rm PA}\approx150$--$190\degr$). The trough is largely the signature of imposing an axisymmetric model on a non-axisymmetric annulus -- the identical subtraction applied to the Band~6 control reproduces it at roughly half the observed depth -- although a genuinely depleted azimuth cannot be excluded. Because it broadens the distribution of amplitudes recovered when the template is rotated to other position angles, the significance against this empirical null falls to $2.6\sigma$ and we adopted that figure. What supports the measurement is its behaviour with frequency: the identical pipeline applied at 95, 106 and 343~GHz detects the crescent at $13.7\sigma$, $13.9\sigma$ and $27\sigma$, with $A/A_{\rm pred}=1.11$, 0.80 and 1.03, so the amplitude tracks the dust spectral energy distribution across four independent datasets, synthesised beams and array configurations, which is not the behaviour of a deconvolution or calibration artefact. An attempt to confirm the result in the visibility domain is inconclusive, the maximum discrimination available at this depth being ${\approx}2.5\sigma$. Robustness checks and the visibility-domain fit are described in Appendix~\ref{app:crescent_multiband}.

In summary, the 6.6~mm image contains an azimuthal excess at the position of the Band~6 crescent, with the amplitude expected from its emission at higher frequencies. The detection is significant at $4.3\sigma$ against beam-correlated noise but at $2.6\sigma$ against the empirical null, and we therefore regard it as tentative: corroborated by the behaviour of the same measurement at 95--343\,GHz, rather than established independently. If real, the 6.6~mm emission implies that pebble-sized grains are concentrated at the crescent as could occur in a strong dust-trap within a vortex. A definitive test requires deeper observations, with an rms of ${\lesssim}2\,\mu$Jy\,beam$^{-1}$ at which the predicted peak would be recovered at ${\gtrsim}8\sigma$ per beam. Ideally new observations should also improve on the angular resolution achieved here to separate the crescent spatially from the adjacent rings.

\subsection{Spectral index calculations}
\label{sec:spec_index}

\subsubsection{Spectral index map}

The spectral index, $\alpha$, of the emission we receive from the protoplanetary disc of HD~163296 can reveal to us properties of the underlying dust population. Here we calculate the spectral index in two ways, firstly we derive $\alpha$ directly from images and in the next section we consider only radial profiles. 
We create images from ALMA observations at 6.6~mm, 3.2~mm, 2.8~mm and 0.9~mm, corresponding to band-centre frequencies of 45.5, 94.5, 106.4 and 343.5 GHz, and use a combination of visibility weighting, applying uv-tapering and image smoothing to achieve four images with an identical synthesising beam of 0$\farcs$21. This is an important step as it ensures that units are consistent in the calculation. Integrated over the disc these images contain $6.9\pm0.1$, $61\pm1$, $84\pm1$ and $1824\pm23$~mJy at 6.6, 3.2, 2.8 and 0.9~mm respectively. Here the flux uncertainties quoted are statistical, the absolute flux-scale accuracy of ALMA (5 per cent in Bands~1 and~3, 10 per cent in Band~7) is not folded into them but is carried separately through the fits.
Having verified the imaging results with the independent \textsc{gpuvmem} process, we continue now with images from \textsc{tclean} as this affords us more flexibility in being able to force identical beams across the four wavelengths compared to the unsupervised maximum entropy method. The four images are registered to a common phase centre to within 5~mas before the fit, which matters here because a relative astrometric offset between bands produces a dipole in $\alpha$ along the direction of that offset.

\begin{figure*}
    \centering
    \includegraphics[width=0.98\linewidth]{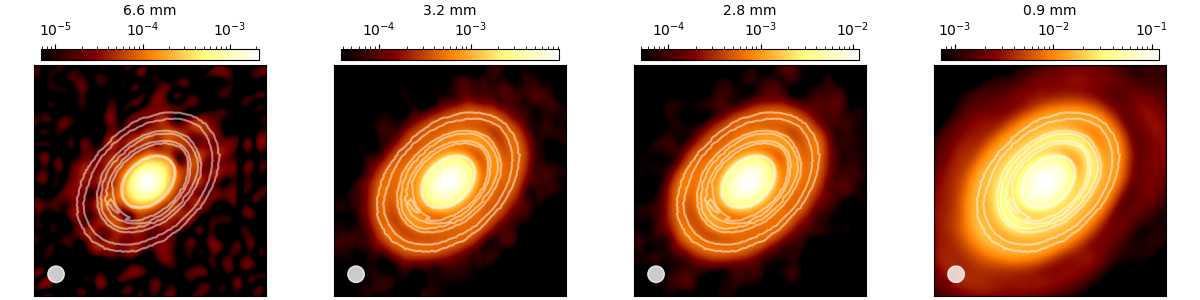}
    \caption{Images reconstructed at four different observing wavelengths with a beam of size $0\farcs21\times0\farcs21$. Overlaid in white: Contours from the high resolution imaging at 1.3~mm that highlight the position of key substructures such as the B67 and B100 rings and the asymmetric crescent at 56 au. Contours are plotted at 30,60 $\times\sigma_{\rm Cont, B6}$. }
    \label{fig:circIms}
\end{figure*}

\begin{figure*}
    \includegraphics[width=0.9\linewidth]{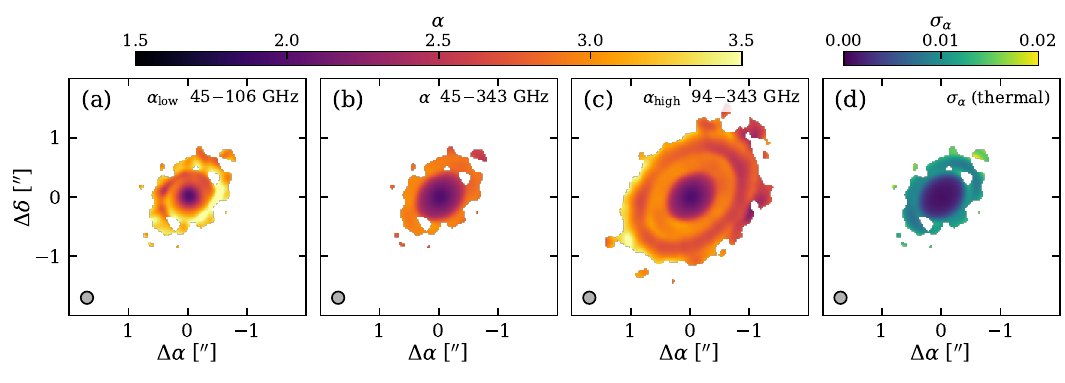}
    \caption{\textbf{(a)} Spatially resolved spectral index calculated for our low frequency data between Band 1 - Band 3. \textbf{(b)} The spectral index calculated for the entire range of data we consider here. \textbf{(c)} Spectral index calculated for the high frequency data in Bands 3 -7. \textbf{(d)} Thermal component of the uncertainty in the $\alpha$ map propagated from the per-band image rms of the same fit.}
    \label{fig:alpha_map}
\end{figure*}

Figure \ref{fig:circIms} shows the four images as reconstructed with a synthesising beam of 0$\farcs21\times0\farcs$21, which corresponds to $\approx$22~au spatial resolution at the Gaia-derived distance to HD~163296 of 103.7~pc. We ensure that the full extent of the disc is well sampled by the datasets by estimating largest angular scale (LAS) of each dataset as $0.984\,\lambda/L_{5}$, where $L_{5}$ is the 5th percentile of the baseline length distribution, giving $=5.5''$ in Band~1, $8.4''$ and $9.0''$ for the two Band~3
executions, and $2.4''$ in Band~7. At each pixel we fit the slope of the specific intensity as a function of observing wavelength to find $\alpha$, defined as

\begin{equation}
    \alpha = \frac{dlog (F_\nu) }{ d log (\nu) },
    \label{eqn:spec_index}
\end{equation}

\noindent where F$_\nu$ is the flux observed at observing frequency $\nu$. 
The per-pixel uncertainty on $\alpha$ combines two terms that behave differently. Propagating the per-band image rms gives a thermal uncertainty that tracks the local signal-to-noise (S/N), with a median of $\sigma_{\alpha}=0.009$ across the four-band region. The absolute flux-scale uncertainties (10 per cent at Band~7, 5 per cent at Bands~1 and~3) instead shift the whole map by a near-uniform $\sigma_{\alpha}=0.087$, and therefore cancel in any comparison between pixels. Panel~(d) of Figure~\ref{fig:alpha_map} shows the thermal term alone, which carries all the spatial information.

The resulting spectral index maps are shown in Figure~\ref{fig:alpha_map}. Here, we present three indicative indexes: $\alpha_{\rm low}$ from Band~1 and Band~3 (45.5--106.4~GHz, panel a), $\alpha$ from all four bands (45.5--343.5~GHz, panel b), and $\alpha_{\rm high}$ from Band~3 and Band~7 (94.5--343.5~GHz, panel c), together with the thermal uncertainty on the four-band fit (panel d). Their medians over the fitted region are 3.04, 2.81 and 2.82 respectively, with 16th--84th percentile ranges of 2.72--3.32, 2.27--2.94 and 2.57--2.99.

Considering the `full' spectral index map in Panel B,  within the first $\approx$20~au separation from the star the central regions show a very low spectral index. As a point of comparison, the median disc-averaged value calculated from observations is $\alpha\approx$2.3 \citep{Andrews2018ScalingDisks}, whereas $\alpha=$2.0 represents the limit at which mm emission has become optically thick. In the case of HD~163296 we know that the Band 7 emission is optically thick and that \citet{Sierra2021MoleculesEmission} find the Band 3 emission to be optically thin. A relatively low spectral index (<2.0) is consistent with the results from Section \ref{sec:freefree} which suggest the presence of a contribution from free-free emission processes or with an optically thick disc emission where scattering is more prevalent \citep{Sierra2020EffectsDisks}. As previously discussed, the Band 1 contribution is important in this calculation because it is tracing larger pebbles for which we have not previously had any spatially resolved information. The 6.6~mm has the lowest signal to noise of the four images, as a result some of its features are recognisable in the spectral index map; regions where the Band 1 image is bright correspond with low $\alpha$ values, noting that the value for the ISM is $\approx$3.7 \citep{Wilson1994}, i.e. such a value represents very little dust evolution or the result of a collisional cascade \citep{Dohnanyi1969CollisionalDebris} as is more common in more evolved debris discs \citep{Pan2012SELF-CONSISTENTCASCADES, Gaspar2012ModelingDistributions,Lohne2020RelatingWavelengths}.
The map in panel b of Figure~\ref{fig:alpha_map} shows no significant azimuthal asymmetry. We quantify this with $\Delta\alpha$, the mean spectral index in the north-western half of the disc minus that in the south-eastern half, split along the minor axis over the deprojected annulus $0\farcs2 < r < 1\farcs2$ so that the unresolved central emission is excluded. Since the flux-scale term cancels in a same-map difference, we assess $\Delta\alpha$ against an empirical null rather than a formal error: the identical split repeated with the dividing axis rotated in $15\degr$ steps. The measured $|\Delta\alpha| = 0.039$ is smaller than the root-mean-square of the ten other dividing directions, 0.047, and five of them exceed it ($p \approx 0.5$); the equivalent measurement in $\pm30\degr$ wedges about the major axis, $-0.060$, lies in the same range. We therefore report a limit rather than a measurement; the spread between dividing directions, 0.007--0.076, sets the level below which an azimuthal gradient in $\alpha$ could not be identified in these data.

Panels (a) and (c) of Figure \ref{fig:alpha_map} differ systematically. Measuring over the pixels common to both, $\alpha_{\rm low}$ exceeds $\alpha_{\rm high}$ by a median of 0.35, and does so in 90 per cent of pixels.
This is expected if the disc is optically thick at the highest frequency and optically thin at the lowest, as is the case here \citep{Sierra2021MoleculesEmission}; where the emission is optically thick the observed slope tends towards 2, and self-scattering by large grains depresses it further \citep{Zhu2019OneScattering, Liu2019TheSelf-scattering, Sierra2020EffectsDisks}. 
Only towards Band~1 frequencies is the emission optically thin enough for $\alpha$ to approach the intrinsic slope of the dust opacity. A comparable decline of $\alpha$ with frequency across this range has recently been reported for bright discs in Taurus \citep{Painter2025DetailedTaurus} and so we chose to present both of them here, in addition to the single index calculated across 45--343~GHz.

We verified that this image-plane estimator is not biased by the pixel covariance of the separately deconvolved maps by repeating the measurement with a joint multi-term reconstruction. The comparison is presented in Appendix~\ref{sec:mtmfs}

\subsubsection{Spectral index radial profile}
\label{sec:alpha_profile}

Averaging the disc emission azimuthally increases the S/N as a function of radius, allowing us to investigate deeper into regions of the disc than can be achieved with the spectral index map.  
From images created with \textsc{tclean} we extract deprojected radial profiles using \textsc{gofish} \citep{Teague2019GoFish:Disks} using an inclination to the line of sight of the observer of 46.7$^{\circ}$, a position angle of 133.3$^{\circ}$ and a distance to the object from Gaia DR3 of 103.7~pc \citep{Lindegren2018Gaia2}. At each radial location we fit Equation \ref{eqn:slab_Inu} to the four photometric points to derive a spectral index radial profile. The uncertainties on the image-plane $\alpha$(R) profile were calculated by propagating ALMA flux calibration uncertainties (10$\%$ for Band 7 and 5$\%$ in Bands 1 and 3) with the statistical error on the fit to Equation \ref{eqn:spec_index} at each radius. 

\begin{figure}

    \centering
    \includegraphics[width=0.98\linewidth]{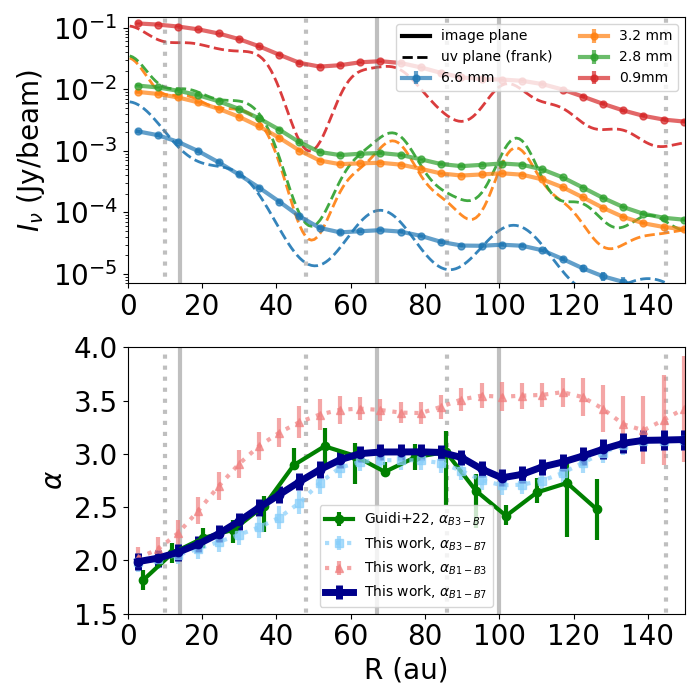}
    \caption{\textbf{Top:} Radial intensity profiles extracted from both the image and uv-plane for observations of HD~163296 at different wavelengths. Profiles from the image plane are derived from images created with an identical beam size of 0.21$\arcsec$, uv-plane profiles are fitted to datasets that are truncated beyond uv-distance= 2063~k$\lambda$. \textbf{Bottom:} Spectral index as a function of radial separation in the disc using three different wavelength combinations. }
    \label{fig:alpha_this_work}
\end{figure}

The resulting spectral index profile is presented in Figure \ref{fig:alpha_this_work}, and from this initial calculation, we can immediately see some expected properties. For example, our image-plane derived $\alpha$(R) shows a characteristic rise from inner regions towards outer regions of the disc that has been seen before in many protoplanetary discs \citep{Testi2014,Perez2015GRAIN25}. There are inflection points in the profile at the position of the two outer dust rings, B67 and B100. This likely reflects some combination of the growth of locally concentrated particles situated within these rings that can trap dust particles efficiently and preferentially retain larger grains. Alternatively, an increase in optical depth, as that previously identified in the rings of HD~163296 by \citet{Dullemond2018} and \citet{Sierra2021MoleculesEmission}, could also explain this behaviour. 

The $\alpha(R)$ profile derived from the uv-plane is plotted in Figure \ref{fig:alpha_this_work} as a comparison to the one derived from the image plane. The uv-plane profile agrees in shape with the image-plane one but lies systematically below it, by a median of ${\approx}0.34$ across the fitted range and by up to ${\approx}0.8$ at individual radii. We suspect this offset arises from a combination of super-resolved, unconvolved nature of the \textsc{frank} profiles and from the residual differences in uv-sampling between the four datasets, and we bear in mind the warnings of \citet{Viscardi2025DustMeasurements}; that \textsc{frank} artefacts can be introduced to such analyses at low S/N. Further details on $\alpha(R)$ calculated in the uv-plane can be found in Appendix \ref{app:frank_alpha}. We adopted the image-plane profiles for the dust modelling of Sect.~\ref{sec:multiWav_methods}; the constraint on $q$ is derived from the intensity profiles rather than from $\alpha(R)$ and so does not inherit this offset directly. We verified this directly by repeating the dust-property fit with the uv-plane profiles substituted for the image-plane ones; the preferred $q$ is unchanged, although the fits are significantly poorer. The comparison is presented in Appendix~\ref{app:frank_alpha}.

We also compared to the results of \citet{Guidi2022DistributionStudy}, where the high resolution ALMA data ($\theta<0.1\arcsec$ at 0.9,1.3,2.1 and 3.0~mm) are combined with lower resolution VLA data ($\theta\approx$0.1 at 8.5 and 9.7~mm, $\theta>$0.35 at 27.4 and 33.6 mm). The $\alpha(R)$ profile derived from the uv-plane show more radial features than that of the image plane, where radial features have been smoothed through convolution with the synthesised beam and the addition of residual rms noise. 
This work recovers some of the key features identified by the work of \citet{Guidi2022DistributionStudy}, including local minima at the position of dust rings (B67, B100) and an $\alpha(R)$ profile that is shallow in inner regions and steeper towards the outer disc. The two profiles are generally consistent within the error bars. The main difference between the two profiles is found within the gap D48, where this work finds a local minimum instead of a local maximum as in \citet{Guidi2022DistributionStudy}. At this radius an asymmetric crescent is detected in high resolution observations \citep{Isella2018TheDisk}, and its presence has an effect on the radial profile of \citet{Guidi2022DistributionStudy} at 55~au. Whereas in the ALMA 6.6~mm observations the feature is not clearly detected. To do so would require increased angular resolution and deeper sensitivity.

Using the various data taken at independent wavelengths that has been assembled here, we can demonstrate that the spectral index calculation depends strongly on the choice of observing wavelengths, a key consideration for planning future observations that wish to calculate disc spectral indices. Figure \ref{fig:alpha_this_work} shows the $\alpha(R)$ profiles calculated using different combinations of the data analysed in this work. In this work we use the $\alpha(R)$ calculated from all the datasets shown in Figure \ref{fig:circIms} for all further analysis and constraints on dust grain properties. 
The rise of $\alpha$ with radius is present in every wavelength combination, the Band~1 data add a second, systematically higher profile. Measured between 45.5 and 106.4~GHz, $\alpha$ exceeds the value measured between 94.5 and 343.5~GHz at every radius, by a median of 0.46 (Figure~\ref{fig:alpha_this_work}).
The emission at 6.6~mm is closer to optically thin, so the low-frequency index is less depressed by optical depth and scattering. At the sensitivity of these Band 1 data a four-band chi-squared fit is dominated by Band 7; the Band 1 information appears much more clearly in the low-frequency pair, where Band 7 is excluded by construction.
This is important to bear in mind when considering the fact that most protoplanetary disc spectral indices are calculated between measurements made using Band 3 in combination with Band 6 or 7 measurement. Band 1 observations towards a large population of discs in a star forming region that are well supported by archival observations would be able to indicate the extent to which this difference could affect our current understanding of dust evolution in protoplanetary discs. In the following section we analyse what impact the addition of Band 1 observations has on the properties of the underlying disc dust distribution that we can derive.

\subsection{Constraints on dust properties}

\subsubsection{Constraining dust properties with a 1D slab model}
\label{sec:multiWav_methods}

To constrain the physical conditions of the disc around HD~163296, we fit radial profiles from each of the observations taken at different observing wavelengths to the formal solution to the radiative transfer equation which assumes that thermal continuum emission can be described by
\begin{equation}
    I_\nu = B_\nu (T_{\rm d}) \big[ 1- \rm exp\big(-\tau_0 ( \nu/\nu_0)^\beta\big)\big],
    \label{eqn:slab}
\end{equation}

\noindent where T$_{\rm d}$ is the dust temperature, $\tau$ is the optical depth, $\nu$ the observing frequency and $\nu_0$ the representative frequency. $\beta$ is the dust opacity spectral index, which contains the dust properties. B$_\nu$ is the Planck function for calculating radiative emission from a blackbody, which results in brightness decreasing from the sub-mm regime towards larger wavelengths. The optical depth of the emission at a given frequency, $\tau_\nu$, depends on the surface density of dust, $\Sigma_{\rm d}$ and the opacity spectrum, $\kappa_
\nu$, which also take the form of a power law, so that
\begin{equation}
    \kappa_\nu =  \tau_\nu/ \Sigma_{\rm d} = \kappa_0 (\nu / \nu_0)^\beta.
    \label{eqn:kappa}
\end{equation}

\noindent The key assumption in this analysis is that the multi-wavelength emission originates from the same dust population, with a characteristic temperature and density at each radial location in a 1D slab. Equation \ref{eqn:slab} considers only thermal emission and does not account for scattering, which can have a significant effect. Following \citet{Carrasco-Gonzalez2019TheObservations,Sierra2021MoleculesEmission,Guidi2022DistributionStudy} we account for this by adding a term so that the solution to the radiative transfer equation becomes

\begin{equation}
    I_\nu = B_\nu (T_d) [ 1 - \rm{exp}(-\tau_\nu / \mu ) + \omega_\nu F(\tau_\nu, \omega_\nu)], 
\label{eqn:slab_Inu}
\end{equation}

\noindent where the modifying factor $F(\tau_\nu, \omega_\nu)$ is given by 

\begin{equation}
\begin{split}
F(\tau_\nu, \omega_\nu) =\; & 
\frac{1}{
\exp(-\sqrt{3}\, \epsilon_\nu \tau_\nu)(\epsilon_\nu - 1) - (\epsilon_\nu + 1)
} \\
& \times \left[
\frac{1 - \exp\left(-(\sqrt{3}\, \epsilon_\nu + 1/\mu)\tau_\nu\right)}{\sqrt{3}\, \epsilon_\nu \mu + 1} \right. \\
& \quad + \left. \frac{\exp(-\tau_\nu/\mu) - \exp(\sqrt{3}\, \epsilon_\nu \tau_\nu)}{\sqrt{3}\, \epsilon_\nu \mu - 1}
\right],
\end{split}
\end{equation}

\noindent where $\epsilon_\nu = \sqrt{1 - \omega_\nu}$, $\omega_\nu $ is the albedo, and $\mu = \rm{cos}(i)$ where i is the inclination of the disk relative to the plane of the sky. $\tau_\nu$ is the total optical depth, to which there is a contribution from both scattering and absorption, which can be written as $\tau_\nu = \Sigma_d \kappa_d/ (1-\omega_\nu)$.

At each radial bin we sample the posterior distributions of the three parameters $\log_{10} T_{\rm d}$, $\log_{10} \Sigma_{\rm d}$ and $\log_{10} a_{\rm max}$ with the affine-invariant ensemble sampler \textsc{emcee} \citep{Foreman-Mackey2013EmceeHammer}, using 24 walkers (eight per parameter) initialised uniformly in $\log_{10}$-space across the prior ranges described below. Whilst all three parameters are sampled, the temperature is constrained by a deliberately restrictive prior tied to the profile of \citet{Sierra2021MoleculesEmission}, such that $\Sigma_{\rm d}$ and $a_{\rm max}$ are in effect the free parameters of the fit (see below). The log-likelihood at each bin is
\begin{equation}
    \ln \mathcal{L} = -\frac{1}{2}\sum_{\lambda} \left[ I_{\rm obs}(\lambda) - I_{\rm mod}(\lambda)\right]^{2} / \sigma^{2}(\lambda),
\end{equation} 

\noindent where $I_{\rm mod}$ is given by Equation \ref{eqn:slab_Inu} and $\sigma$ is the quadrature sum of the statistical uncertainty on the azimuthally averaged intensity and the absolute flux-calibration uncertainty of ALMA observations (10\% at Band~7, 5\% at Bands~3 and 1). The only free parameters contributing to Equation \ref{eqn:slab_Inu} remaining are the surface density, $\Sigma_{\rm d}$, dust temperature, $T_{\rm d}$ and the maximum grain size in the dust size distribution, $a_{\rm max}$, where $a_{\rm max}$ sets the opacity $\kappa_\nu(a_{\rm max})$.

Sampling proceeded in two rounds, following the procedure of \citet{Sierra2024ConstraintsEmission,Sierra2025HighLkCa15}\footnote{available publicly at https://github.com/anibalsierram/DustProperties}. The first round runs 5000 steps per walker with only the temperature prior of Equation \ref{eqn:Tprior} applied. Because the $\Sigma_{\rm d}$--$a_{\rm max}$ degeneracy can produce multi-modal posteriors in individual bins, a second round of 1000 steps adds a Gaussian prior centred on the median of the first-round posterior values within $\pm0\farcs1$ of each bin, with a width set by their 32nd--68th percentile range which suppresses unphysical bin-to-bin jumps. 
We verified the convergence by measuring integrated autocorrelation times $\tau$ across the fitted radial range. For $r \gtrsim 0\farcs45$, $\tau \approx 30$--$90$ steps, such that chain lengths exceed $60\tau$ with effective sample sizes $\gtrsim 10^{3}$ per bin. In the innermost, optically thick bins ($r \lesssim 0\farcs35$) the $\Sigma_{\rm d}$--$a_{\rm max}$ degeneracy is higher, but  we exclude $r < 0\farcs21$ from interpretation anyway as these regions remain unresolved in the data presented here. In addition to the integrated autocorrelation times we also computed the mean acceptance fractions (0.4--0.65), which are measured at representative radii spanning the fitted range. Convergence was corroborated by inspection of the trace and corner plots that are produced for every radial bin. The quoted parameter values are posterior medians, with uncertainties derived from the posterior percentiles.

\begin{figure}
    \centering
    \includegraphics[width=0.95\linewidth]{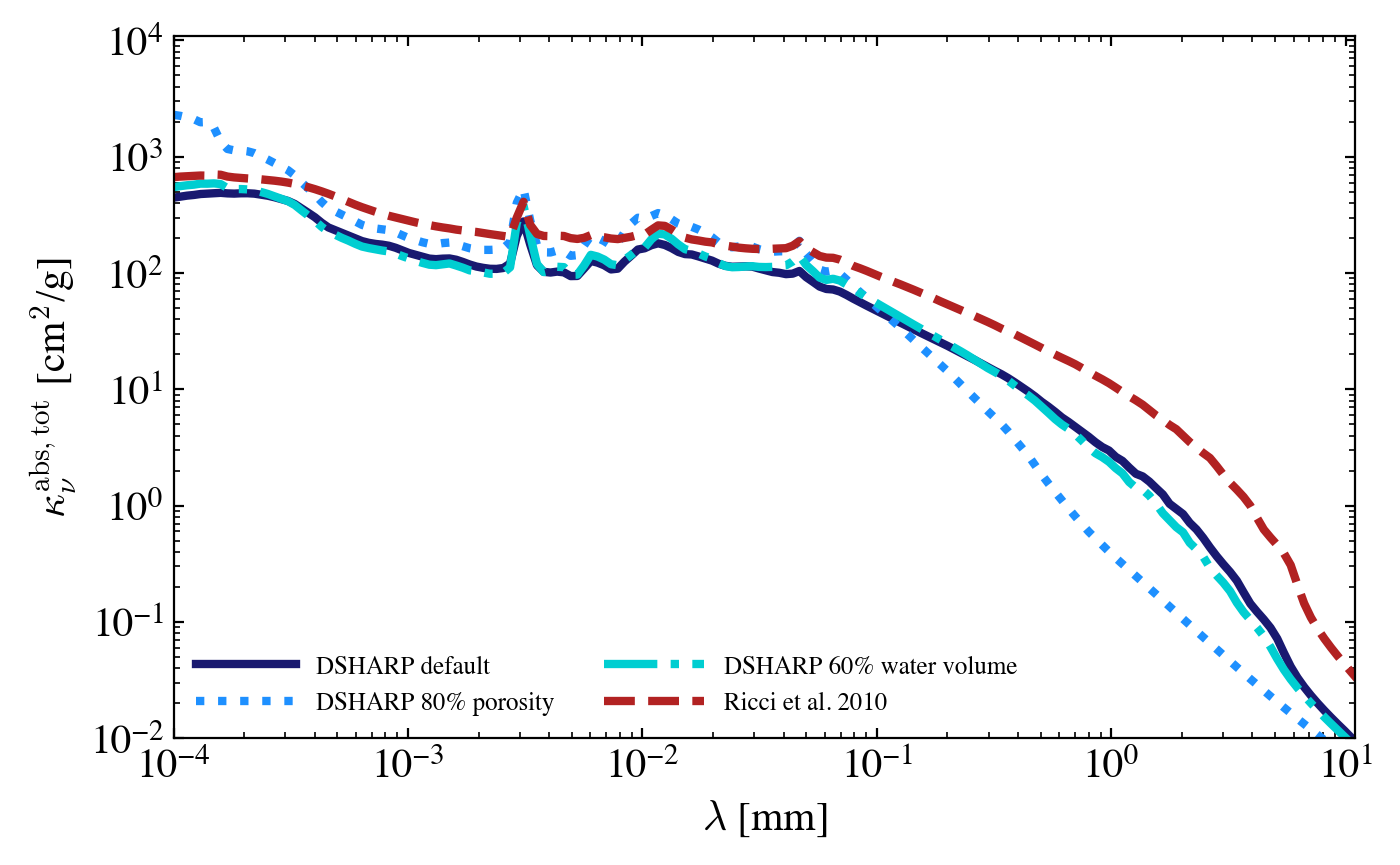}
    \caption{Absorption opacity as a function of wavelength for the different grain models used in this work, averaged over the size distribution and normalised per g of mass. }
    \label{fig:opacities}
\end{figure}

The parameters that are derived from this process depend strongly on the model of dust that is chosen, specifically on the opacity value, $\kappa_\nu$. An exhaustive investigation of the precise volume fractions and component contributions to the dust mixture is beyond the scope of this current work \citep[see][for an investigation of this kind into the disc of CI Tau]{Zagaria2025Multi-frequencyTau}, we instead chose an indicative range of appropriate dust opacities that have been utilised in previous work. We initially adopted DSHARP opacities \citep{Birnstiel2018TheModel}, which use optical constants for astronomical silicates from \citet{Draine2003InterstellarGrains}, of water ice from \citep{Warren2008OpticalCompilation} and for troilite and refractory organics from \citep{Henning1996DustAggregates.}. We fit for the fiducial `default' dust model as described in \citet{Birnstiel2018TheModel}, but also create two further solid mixes using the \textsc{dsharp\_opac} package. These are a population of grains that have an increased water content (water volume fraction increased to 60\%), and we also consider the vacuum volume fraction, i.e. the porosity of the grains. Maintaining the same relative volume fractions, we increase the porosity to 80\% as in \citet{Birnstiel2018TheModel}, this time achieving mixing with the Maxwell-Garnett rule for inclusions in a background matrix (in this case vacuum), rather than the Bruggeman rule which is used in the other cases. Considering the effect of porosity on the opacity of the grains is motivated by analysis of the dust composition on the comet 67P/Churyumov-Gerasimenko in which high porosity was favoured \citep[density by volume is constrained to 70-75\%  and 75-80\% in][respectively]{Kofman2015PropertiesRadar,Jorda2016TheObservations}, as it also was in an investigation of the dust in HL Tau using polarisation observations \citep{Zhang2023PorousDisk}.
The composition of each of the grain mixtures is given in Table \ref{tab:grains}. We also applied an additional opacity mixture, as even though some DSHARP opacities are found to be the best fit to observed SEDs in some discs \citep[e.g. LkCa15][]{Sierra2025HighLkCa15}, this is not necessarily the case for all discs \citep[e.g. CI Tau, ][]{Zagaria2025Multi-frequencyTau}. Therefore, we also chose to make a comparison with the `ricci' opacities \citep{Ricci2010DustDisks}, which contain carbonaceous species and increased porosity (see Table \ref{tab:grains}). The total opacity as a function of grain size is shown in Figure \ref{fig:opacities}, where it is demonstrated that porosity tends to decrease the opacity at longer wavelengths, whilst adjusting the water content has a more subtle effect. The ``ricci" grains, however, result in increased opacity values for all wavelengths greater than a few microns, in cases where this opacity is the best fit, the corresponding dust disc mass will be much lower. The grains are distributed over a size distribution following dn/da$\propto a^{-q}$, letting $q$ take values of either 2.5, 3.0 or 3.5. 

The dust surface density and maximum grain size are assigned uniform priors in $\log_{10}$-space within $10^{-6} < \Sigma_{\rm d} < 10$~g\,cm$^{-2}$ and $0.01 < a_{\rm max} < 30$~cm. The dust temperature is instead assigned a Gaussian prior,

\begin{equation}
    p(T_{\rm d}) = \exp \Big[ -\frac{1}{2} \Bigg(\frac{(T_{\rm prior} -
    T_{\rm d})^2}{\sigma_{\rm T_{\rm prior}}^2} \Bigg) \Big] ,
    \label{eqn:Tprior_gauss}
\end{equation}

centred on the temperature profile derived by \citet{Sierra2021MoleculesEmission} with a width of 1K, from the \citet{Zhang2021MoleculesDistributions} MAPS analysis, which is well described by

\begin{equation}
    T_{\rm d } = (27.7\pm1.3) \times (r ~/~ 50~ \rm{au}) ^ {(-0.46\pm0.04)}~ .
    \label{eqn:Tprior}
\end{equation}

This deliberately restrictive choice breaks the degeneracy between $T_{\rm d}$ and $\Sigma_{\rm d}$ and matches the treatment of \citet{Sierra2021MoleculesEmission}, enabling direct comparison with that work. In tests with broader temperature priors ($\sigma_{T_{prior}}=1$--25~K), the retrieved parameters follow the $T_{\rm d}$--$\Sigma_{\rm d}$--$a_{\rm max}$ degeneracy, yielding less precisely constrained solutions whose interpretation depends increasingly on the poorly known temperature.

\begin{table*}[t]
\centering
\caption{Volume fractions of the different components that are mixed to create the dust models utilised in fitting the observed profiles in this work.}   
\begin{tabular}{lcccccc}
\hline\hline

\textbf{Name}              & \multicolumn{6}{c}{\textbf{Volume Fraction}}                                  \\
\hline
                  & Water  & Silicates & Troilite & Organics & Carbonaceous & Vacuum \\
DSHARP default    & 0.36 & 0.17    & 0.03   & 0.44   & 0.00              & 0.00    \\
DSHARP high water & 0.60 & 0.11    & 0.02   & 0.23   & 0.00              & 0.00    \\
DSHARP porous     & 0.07 & 0.03    & <0.01   & 0.09   & 0.00              & 0.80    \\
Ricci et al. 2010 & 0.42  & 0.07     & 0.00      & 0.00      & 0.21             & 0.30   \\
\hline
\end{tabular}
 \label{tab:grains}  
\end{table*}

\begin{table}
\caption{Goodness of fit for each dust composition mixture. } 
\label{tab:chi2}
\centering
\begin{tabular}{l c c c c}
\hline\hline
dust model & $q$ & $\chi^{2}_{\nu}$ & $p$ & Dust mass (M$_{\rm J}$) \\
\hline
default & 2.5 & 2.02 & $3\times10^{-4}$ & 1.5 \\
default & 3.0 & 1.31 & 0.25             & 1.7 \\
default & 3.5 & 1.41 & 0.13             & 2.4 \\
porous  & 2.5 & 6.74 & $<10^{-10}$      & 12.9 \\
porous  & 3.0 & 6.06 & $<10^{-10}$      & 12.7 \\
porous  & 3.5 & 5.41 & $<10^{-10}$      & 12.4 \\
ricci   & 2.5 & 13.1 & $<10^{-10}$      & 0.07 \\
ricci   & 3.0 & 7.87 & $<10^{-10}$      & 0.08 \\
ricci   & 3.5 & 3.18 & $4\times10^{-10}$ & 0.12 \\
water   & 2.5 & 2.23 & $3\times10^{-5}$ & 2.5 \\
water   & 3.0 & 1.18 & \dots            & 2.5 \\
water   & 3.5 & 1.88 & $2\times10^{-3}$ & 3.3 \\
\hline
\end{tabular}
\tablefoot{Each mixture is a combination of the composition model in the first column, and a grain-size power-law index $q$ in the second column. $\chi^{2}_{\nu}$ is the reduced $\chi^{2}$ of Eq.~\ref{eq:chi2} over all four bands and 80 radial bins ($\nu=160$). $p$ is the F-test probability relative to the best-fitting setup (high-water, $q=3.0$). In the final column the dust mmass that corresponds to each model is given. }
\end{table}

\begin{figure*}
    \centering
    \includegraphics[width=0.3\linewidth]{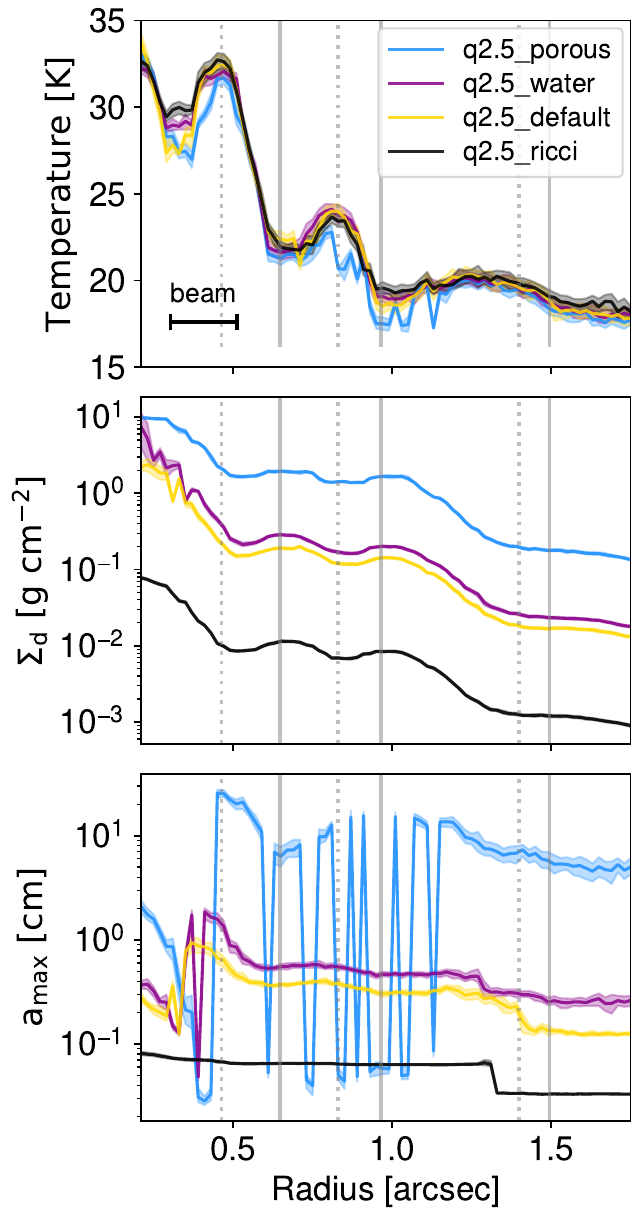}
    \includegraphics[width=0.3\linewidth]{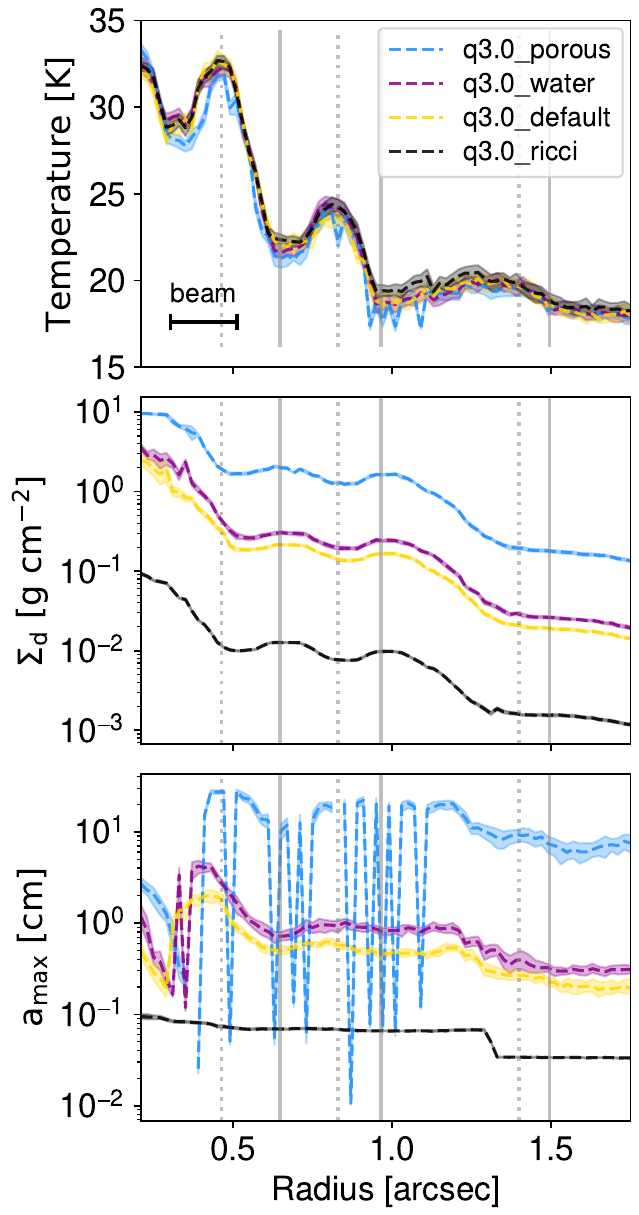}
    \includegraphics[width=0.3\linewidth]{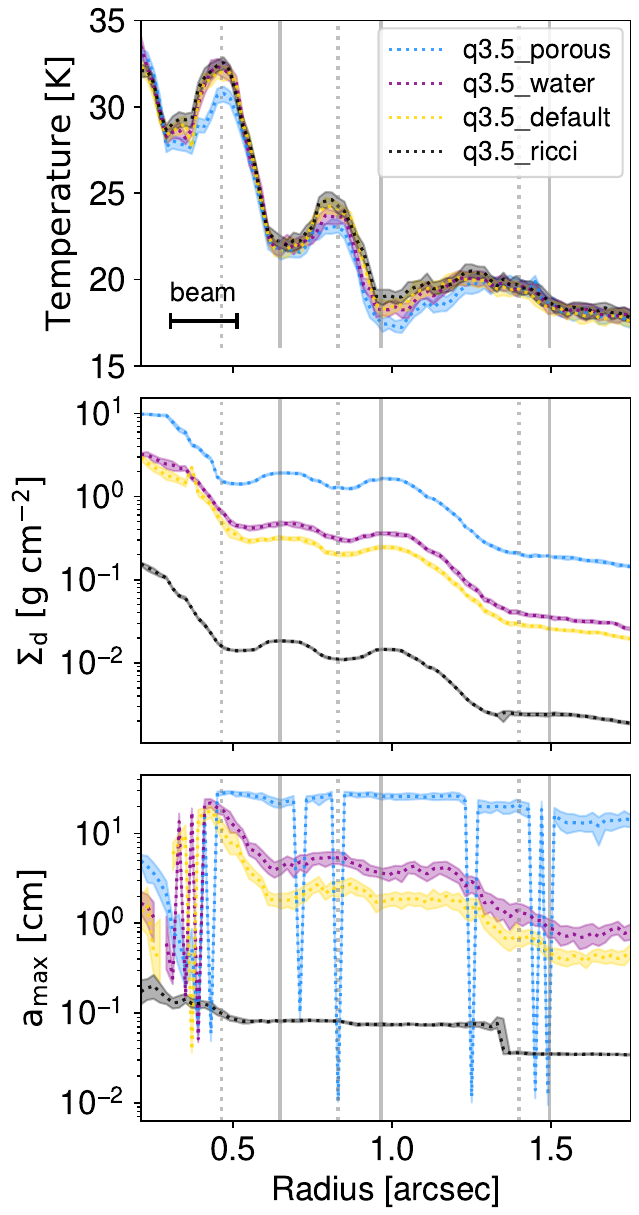}
    \caption{Constraints on dust properties derived from the radial intensity profiles. In each vertical column results are shown for a specific  grain size distribution power law index, q, as indicated in the legend. In each column  results for each of the four grain composition mixes are shown.}
    \label{fig:grain-constraints}
\end{figure*}

\subsubsection{Results from this work}

Here, we explore the impact of including Band 1 ALMA observations on placing constraints on the properties of the underlying dust population, using the methodology described in Section \ref{sec:multiWav_methods}. By tracing the larger, pebble sized grains in Band 1, we were able to more directly trace the contribution of the larger grains in the disc, rather than attempting to extrapolate from the shorter wavelength results. Similar analyses have been carried out using observations of HD~163296 in the past. \citet{Sierra2021MoleculesEmission} used moderate-resolution ALMA observations ($\theta\approx0\farcs19$) at four independent wavelengths between 1.17 and 3.20~mm and \citet{Guidi2022DistributionStudy} achieved a wider frequency range by including spatially-resolved VLA observations of HD~163296 in their analysis, which covers wavelengths from 0.9~mm to 3.4~cm. The \citet{Guidi2022DistributionStudy} study leverages the highest angular resolution observations of HD~163296 with ALMA, enabling an excellent radial precision in the derived results. In this work, we investigate the extent to which adding a spatially resolved tracer of larger pebbles ($\lambda_{\rm obs} = 6.6~$mm) in the disc impacts our ability to constrain the properties of the underlying dust population. Our angular resolution is comparable to that of \citet{Sierra2021MoleculesEmission}, whereas our frequency coverage is more similar to that of \citet{Guidi2022DistributionStudy} but with improved sensitivity and angular resolution for the longest wavelength data.

We chose to carry out this analysis using the intensity profiles extracted from the \textsc{tclean}-produced images that are shown in Figure \ref{fig:alpha_this_work}, rather than those from the uv-plane. This is because we followed \citet{Viscardi2025DustMeasurements} who find that artefacts can appear in \textsc{frank} profiles where signal to noise is low, or where there is an abrupt change in the intensity profile and occur even in cases of high S/N reached by observations. In protoplanetary discs, such a sharp change might occur at the inner disc edge or at the edge of gaps in the dust density distribution. These artefacts can influence the results achieved for both compact discs and extended structured discs to a significant extent. This was shown by \citet{Viscardi2025DustMeasurements}, who employed  synthetic data and found that the maximum grain size retrieved in the case of an extended disc was almost two orders of magnitude higher for much of the discs' radial extent in comparison to results from the clean profiles. Furthermore, as we discuss in Section \ref{sec:freefree}, there are known substructures in the inner disc of HD~163296 that even the super-resolution of the \textsc{frank} profile cannot retrieve. For example, we have already mentioned inner gap-ring pairs that are convoluted with the effect from free-free emission in the case of the Band 1 and Band 3 data. Given that we do not retrieve the unresolved substructures of the inner disc, in addition to the uncertainties that can arise when using frank-derived radial profiles, we therefore opt to carry out our analysis using the \textsc{tclean} profiles.

Figure \ref{fig:grain-constraints} shows the results of the procedure, exploring our chosen range of grain composition mixtures and grain size distributions.  We plot the results only for radii outside of the full-width half maximum of the common synthesised beam of the images ($>0.21"$) to avoid inner regions that are not spatially resolved and that are potentially contaminated with free-free emission. A key assumption underpinning this approach to profile fitting is that the radial brightness profiles contain only thermal emission from dust grains, and so for these inner regions the results by this method are invalid. Although with the current data at hand we can characterise the dust grains emitting from exterior to $\approx$ 22~au in the disc of HD~163296, we encourage future high angular resolution observations at long wavelengths to address this.

To compare the goodness of fit of the different model setups for each combination of opacity mixture and grain-size-distribution index, $q$,  we computed

\begin{equation}
\chi^{2} = \sum_{r}\sum_{\lambda}
\frac{\left[ I_{\rm obs}(r,\lambda) - I_{\rm mod}(r,\lambda)\right]^{2}}
{\sigma^{2}(r,\lambda)},
\label{eq:chi2}
\end{equation}

\noindent summing over the $N_{r}=80$ radial bins with
$0\farcs2 < r < 1\farcs8$ and the four observing frequencies, $I_{\rm mod}$ is the intensity model as given in Equation \ref{eqn:slab_Inu}, and $\sigma$ is the quadrature sum of the statistical uncertainty on the azimuthally averaged intensity and the absolute flux-calibration uncertainty. We quote the reduced statistic $\chi^{2}_{\nu} = \chi^{2}/\nu$ adopting $\nu = N - 2N_{r}$, where N = 80 $\times$ 4 = 320 points, i.e. counting $\Sigma_{\rm d}$ and $a_{\rm max}$ as free parameters at each radius. As discussed in Section~\ref{sec:multiWav_methods} the temperature is prior-dominated, and we confirm below that it is not constrained by the data.
The absolute value of $\chi^{2}_{\nu}$ therefore carries some dependence on this choice, and comparisons between models are made through the ratio of their $\chi^{2}_{\nu}$ values, to which we apply a variance-ratio F-test. For comparisons between setups fitted to all four bands (Table \ref{tab:chi2}) this uses $(\nu_1,\nu_2) = (160,160)$, for the three-band subsets of Table \ref{tab:chi2_bands}, where $N = 240$, it uses $(\nu_1,\nu_2) = (80,80)$. The $p$-values quoted below give the probability of measuring a ratio at least this large if the two setups described the data equally well. We stress that these are relative statements of fit quality, not claims that the best-fitting setup is the true description of the dust: the choice of reference is a convention (the same setups are accepted and rejected if any member of the acceptable set is adopted as reference), and, since all setups are fit to the same data, the p-values should be read as approximate rather than exact probabilities.

Table~\ref{tab:chi2} presents the resulting $\chi^{2}_{\nu}$, the F-test probability relative to the best-fitting setup, and the dust mass implied by each model. The closest fits are achieved by the DSHARP default and high-water mixtures: the best single setup is the high-water mixture with
$q=3.0$ ($\chi^{2}_{\nu}=1.18$), which is statistically indistinguishable from the default mixture with $q=3.0$ ($\chi^{2}_{\nu}=1.31$, $p=0.25$) and $q=3.5$ ($p=0.13$). 
All porous and `ricci' setups are rejected with high confidence ($p < 10^{-8}$ for every $q$), the porous grains struggling in particular to reproduce the Band~1 and Band~7 emission and the `ricci' opacities systematically underestimating the Band~7 emission. With regard to the grain-size-distribution index, the shallow $q=2.5$ distribution is rejected within both acceptable
mixtures ($p = 3\times10^{-3}$ and $3\times10^{-5}$ for the default and high-water mixtures respectively, comparing against $q=3.0$ of the same mixture), whereas q = 3.5 is indistinguishable from q = 3.0 for the default mixture (p = 0.32), and disfavoured for the high-water mixture (p = 2$\times$10$^{-3}$). The dust masses spanned by the acceptable models are 1.7--2.5~M$_{\rm J}$, and the dominant systematic remains the choice of opacity mixture rather than the fitting statistics.

\begin{figure}
    \centering
    \includegraphics[width=0.95\linewidth]{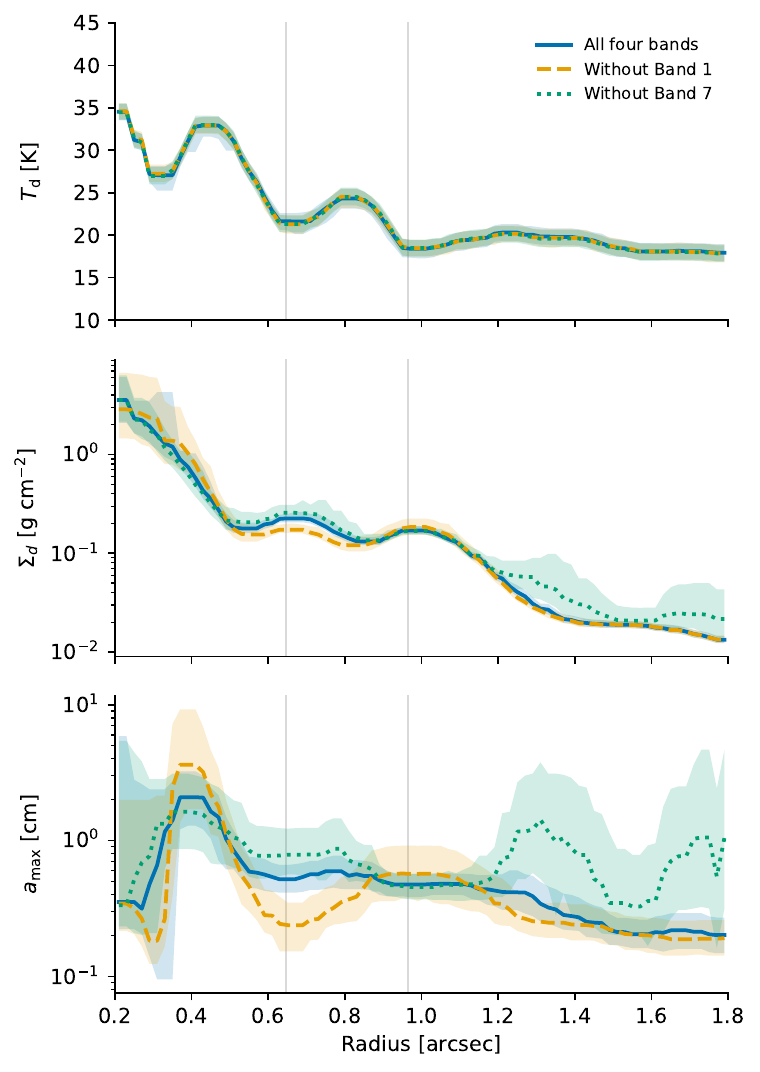}
    \caption{Retrieved dust properties as a function of radius for the
    DSHARP default mixture with $q=3.0$, fitting all four bands (blue,
    solid), the data without Band~1 (orange, dashed) and without Band~7
    (green, dotted). Lines show posterior medians and shaded regions the
    16th--84th percentile credible intervals at each radial bin. Grey
    vertical lines mark the B67 and B100 rings. The temperature (top) is
    set by the prior for every band selection; the constraints on
    $\Sigma_{\rm d}$ (middle) and $a_{\rm max}$ (bottom) degrade through
    the ring region when Band~1 is excluded and in the outer disc when
    Band~7 is excluded.}
    \label{fig:bandsubsetprofiles}
\end{figure}

\begin{figure}
    \centering
    \includegraphics[width=0.95\linewidth]{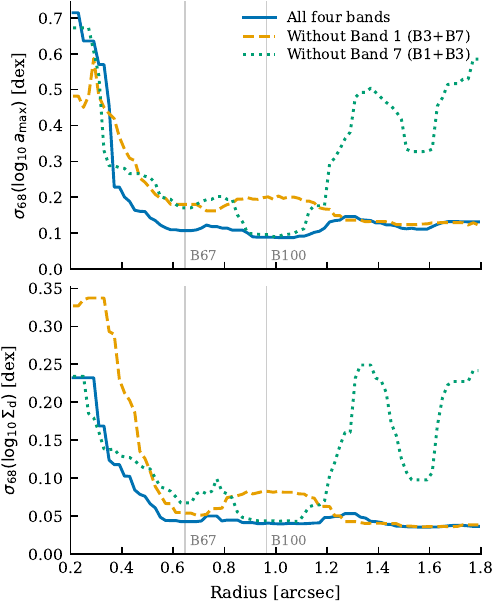}
    \caption{Median 68 per cent credible half-widths of the posterior distributions of $\log_{10} a_{\rm max}$ (left) and $\log_{10} \Sigma_{\rm d}$ (right) as a function of radius, for fits using all four bands (blue), the data without Band 1 (orange, dashed) and without Band 7 (green, dotted), shown for the DSHARP default mixture with $q=3.0$. Grey vertical lines mark the B67 and B100 rings.}
    \label{fig:band1constraints}
\end{figure}

The four frequencies used in this analysis do not contribute equally to each parameter, and it is instructive to identify what each end of the wavelength range provides. The Band~7 emission is partially optically thick and originates from sub-mm grains likely elevated above the midplane, but it anchors the temperature and total emission budget; the Band~1 data achieve the lowest S/N, but are optically thin and trace the largest pebbles. To quantify the contribution of each band, we repeated the full two-round fitting procedure of Section~\ref{sec:multiWav_methods} on reduced datasets in which individual bands are excluded from the likelihood, so that the resulting posteriors derive only from the bands that have been retained (Figure ~\ref{fig:band1constraints}).
This exercise demonstrates that adding Band~1 sharpens the parameter constraints. For the default mixture with $q=3.0$, the median 68 per cent credible half-width of $\log_{10} a_{\rm max}$ across the disc narrows from 0.18 to 0.12~dex when Band~1 is added to the Band~3 and Band~7 data, with the largest gains between $\approx$0\farcs5 and 1\farcs3, i.e. the region containing the B67 and B100 rings, and $\log_{10}\Sigma_{\rm d}$ narrows from 0.06 to 0.04~dex. The radial pattern of these gains follows the Band~1 detections, which are confined to the pebble rich rings. Bands~3 and 7 detect the rings at higher significance than Band~1, yet cannot break the $\Sigma_{\rm d}$--$a_{\rm max}$ degeneracy among themselves. The 6.6~mm point instead constrains a distinct combination of $\Sigma_{\rm d}$ and $a_{\rm max}$, breaking the degeneracy. 
The corresponding profile-level comparison is shown in Fig.~\ref{fig:bandsubsetprofiles}, where the median $a_{\rm max}$ deviates through the ring region without Band~1 and both $\Sigma_{\rm d}$ and $a_{\rm max}$ inflate beyond $r \approx 1\farcs2$ without Band~7. Here the temperature profiles remain intentionally prior-dominated.

Fitting only the Band~3 and Band~7 data with the default mixture, $q=2.5$ is not disfavoured relative to $q=3.0$ ($F=0.81$; $q=2.5$ in fact returns the marginally lower $\chi^{2}_{\nu}$). 
Indeed, without the Band~1 point the fit quality does not vary monotonically with $q$: the lowest $\chi^{2}_{\nu}$ in this subset is returned by $q=3.5$ (1.25), followed by $q=2.5$ (1.58) and $q=3.0$ (1.96), so these data cannot order the three distributions sensibly. Both the four-band fit and the Band~1 + Band~3 subset instead show a well-defined minimum at $q=3.0$. 
Conversely, fitting only the Band~3 and Band~1 data ($\chi^{2}_{\nu} = 1.71$, 1.38 and 5.07 for $q=$ 2.5, 3.0 and 3.5) strongly rejects $q=3.5$ but cannot separate the two shallower distributions, and in the faint outer disc, where the current Band~1 data fall below the detection threshold, Band~7 becomes more significant. Neither end of the frequency range alone sufficiently captures the behaviour of the dust population. Without a $\gtrsim$6.6~mm point, multi-wavelength studies built on, for example, Band~3 with Band~6 or 7, cannot exclude a drift-dominated ($q=2.5$) grain population. Deeper 6.6~mm observations would be required to extend the degeneracy-breaking power of Band~1 beyond the rings. This requirement is consistent with the disc-integrated analysis of \citet{Painter2025DetailedTaurus}, who show that continuum coverage must extend to low frequencies, where the emission remains optically thin, if dust properties are to be recovered reliably. The band-exclusion tests presented here demonstrate that the same holds for spatially resolved measurements.

\begin{table}
\caption{Reduced $\chi^{2}_{\nu}$ of the default-mixture fits as a
function of the wavelength range included in the fit. }
\label{tab:chi2_bands}
\centering
\begin{tabular}{l c c c}
\hline\hline
wavelength range & $q=2.5$ & $q=3.0$ & $q=3.5$ \\
\hline
0.9--7.0~mm (all four bands) & 2.02 & 1.31 & 1.41 \\
0.9--3.3~mm (without Band 1) & 1.58 & 1.96 & 1.25 \\
2.9--7.0~mm (without Band 7) & 1.71 & 1.38 & 5.07 \\
\hline
\end{tabular}
\tablefoot{Computed as in Table~\ref{tab:chi2} over the bands retained in each case
($\nu = N - 2N_{r}$; $N = 320$ for the full range and 240 for the
three-band subsets).}
\end{table}

The physical picture that emerges for HD~163296 is of compact, ice-bearing pebbles with maximum sizes of $\approx$0.1--1~cm in the region of the rings, drawn from a size distribution at least as steep as $q \approx 3.0$. We exclude the top-heavy $q=2.5$ distribution, the value expected where radial drift dominates the evolution of the grain population \citep{Birnstiel2018TheModel}. Instead, our results indicate that in the outer disc fragmentation continues to replenish the small grain population, consistent with the growth that was limited by turbulent fragmentation, which has been previously suggested for the rings of this disc by \citet{Sierra2021MoleculesEmission}. It is also consistent with the interpretation of B67 and B100 as strong dust traps (Section \ref{subsec:cont_ims}). The corresponding dust reservoir, 1.7--2.5~M$_{\rm J}$ ($\approx$540--800~M$_{\oplus}$) for the acceptable models is significant, the planet building reservoir has not yet been exhausted in this particularly massive protoplanetary disc. The presence of centimetre-sized pebbles at 60--100~au might imply favourable conditions for planetesimal formation via the streaming instability within the dust traps.

\begin{figure}
    \centering
    \includegraphics[width=0.9\linewidth]{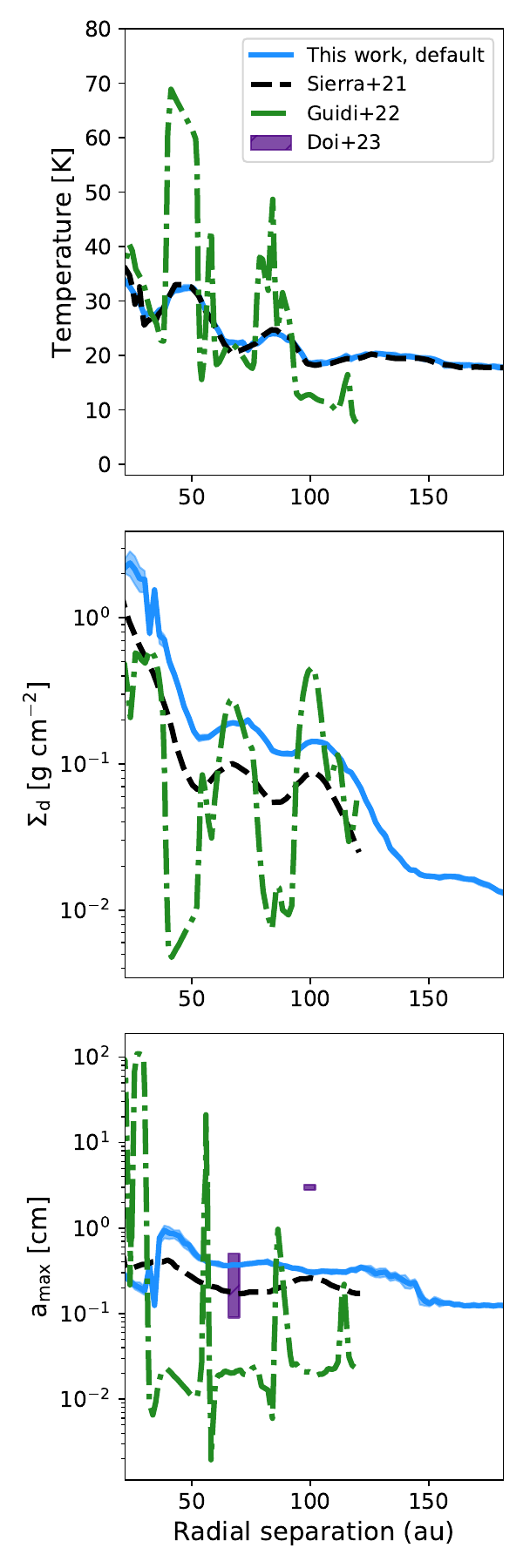}
    \caption{A comparison of the dust disc properties derived by multi-wavelength analyses of HD~163296 in published literature.}
    \label{fig:params_lit}
\end{figure}

\subsubsection{Comparison to published literature}

Similar analyses of the dust in the disc of HD~163296 have been run before, each taking a different approach in either the methodology that is employed or the type of data that is used. In Figure \ref{fig:params_lit} we make a direct comparison with the work of \citet{Guidi2022DistributionStudy} and \citet{Sierra2021MoleculesEmission}, we also compare with the results of \citet{Doi2023ConstraintsBands} who use an alternative method to constrain dust grain sizes by focusing on the dust rings and measuring the ring widths at different wavelengths.

Amongst the previous works constraining dust properties in the disc of HD~163296, \citet{Sierra2021MoleculesEmission} is the most comparable to the current work because we adopted a very similar analysis methodology. Specifically, we adopted the same temperature profile as they use (as demonstrated by the top panel of Figure \ref{fig:params_lit}) and the same approach to fitting the multi-wavelength data. In this work, we find the $\Sigma_d$ profile to be similar to \citet{Sierra2021MoleculesEmission}, but transposed in the positive y direction as a consequence of different dust opacities and changes in the dust opacity due to larger dust grains, as shown in the bottom panel. This increase results in the calculation of a higher mass for the disc. We also find a larger a$_{\rm max}$ throughout the outer disc, evidence that the Band 1 observations are indeed more sensitive to larger, pebble-sized grains. We do not recover the behaviour of a$_{\rm max}$ that was identified by \citet{Sierra2021MoleculesEmission}, where an increase in grain size was found at the B100 ring, which would be consistent with the expected behaviour of a dust trap. A flatter profile at the locations of rings would instead suggest a traffic jam effect, where a high density of particles is building up due to inward motion without necessarily trapping them with a local pressure maximum.

The work by \citet{Guidi2022DistributionStudy} utilises high resolution ALMA observations in conjunction with unresolved VLA observations of the disc. The high angular resolution data enable for much greater precision in the radial profile, allowing for \citet{Guidi2022DistributionStudy} to identify specific features that relate to known substructures in the disc that are not well resolved by this work nor that by \citet{Sierra2021MoleculesEmission}. This results in a $\Sigma_d$ profile that is less smooth and can reveal locally concentrated features. For example, the position of the asymmetric crescent can be identified in the \citet{Guidi2022DistributionStudy} $\Sigma_d$ profile at $\approx$56~au, and the decrease in temperature within the gaps of the disc, furthermore the increase in surface area at the ring positions is much more pronounced in the profiles of \citet{Guidi2022DistributionStudy} than that which we see in the results from this work.
Unlike \citet{Sierra2021MoleculesEmission} and this work, \citet{Guidi2022DistributionStudy} use DIANA opacities \citep{Min2016AstrophysicsDisks}. The DIANA opacities include a mixture of amorphous silicates and amorphous carbonaceous materials and a 25\% volume fraction of vacuum; and so their composition and increased porosity are each contributing towards different optical behaviour, which has consequences for the derived properties. In tests run by \citet{Guidi2022DistributionStudy} to compare directly with the work of \citet{Sierra2021MoleculesEmission}, they find that the DIANA opacities can result in a factor 3 lower maximum grain size that is retrieved relative to the DSHARP opacities, similarly the surface density is also lower by the same factor.

We can also make comparison with the results of \citet{Doi2023ConstraintsBands}, who take a different approach to the studies mentioned so far in this section, instead they constrain the maximum grain size and size distribution power law exponent by measuring the width of dust rings in the disc and comparing it to their physical model. With this method they find 0.9 mm $< a_{\rm max} < 5$ mm and p < 3.3 in the inner and $ a_{\rm max}  > $30~mm and 3.4 < p < 3.7 in the outer ring, these results are also indicated on Figure \ref{fig:params_lit}. We do not find so stark a difference in maximum grain size between the two rings, but the constraints placed for the B67 ring are consistent with the results both in this work and by \citet{Sierra2021MoleculesEmission}. 

Ultimately, these different works on the dust disc of HD~163296 have shown that we can constrain the properties of the dust to within the uncertainties that result from the choice of the dust opacity model. Our investigation here (e.g. Figure \ref{fig:grain-constraints}) leads us to agree with the discussion of \citet{Guidi2022DistributionStudy}, in which they demonstrate that the choice of dust opacity model has a very significant effect on the quantitative values that we derive for the underlying dust population. When similar dust models are adopted however, there is good agreement in the maximum grain size and surface density we constrain, particularly in the case of the B67 ring. The addition of Band 1 observations results in larger maximum grain sizes by a mean factor of two compared to $a_{\rm max}$ calculated by \citet{Sierra2021MoleculesEmission}.

\subsection{Future prospects}

The observations presented here utilise ALMA's lowest-frequency receivers, yielding images that trace thermal emission from the largest grain populations to which ALMA is sensitive. The detection at $\lambda=$ 6.6~mm of the outer ring structures (B67 and B100) is particularly noteworthy, as these features were not recovered in previous VLA imaging at marginally longer wavelengths ($\lambda=$8.5 and 9.7~mm). We attribute this to the superior uv-coverage afforded by ALMA's large antenna count, which together with its collecting area provides a sensitivity advantage in the mm regime. In fact, this performance can be further improved through additional ALMA observations; the original time request was a factor of three larger than the allocation achieved here. Completion of the full programme would have yielded a commensurate improvement in the S/N across the image, and we expect it to have yielded a detection of the outer ring at $\approx 155$au \citep{Huang2018TheSubstructures} detected by shorter wavelength observations. 
Furthermore, the minimum number of antennas available for Band~1 observations in current ALMA cycles is 41 (compared to a mean of 33 employed here; see Table \ref{tab:obs_log}). Taken together, these improvements suggest that ALMA will be capable of detecting fainter and more extended disc substructure at millimetre wavelengths, potentially revealing grain growth and radial drift signatures at larger orbital separations than are currently accessible. 

To demonstrate the potential impact of ALMA Band 1 on protoplanetary disc studies, we needed to make a rough estimate as to how many protoplanetary discs systems can be targeted by ALMA with the purpose of resolving the dust disc, as done here in the case of HD~163296. To achieve this, we assumed that the disc must be angularly large enough that its dust emission can be resolved over at least three synthesised beams radially \citep[i.e. moderate `effective resolution' as defined by][]{Bae2023StructuredDisks}, while also being bright enough at $\approx$7 mm that this emission is recovered at sufficient S/N per beam within a practical integration time. 
We adopted the sample of Class II and transition discs presented in \citet{Manara2023DemographicsFormation}, supplemented with the resolved Herbig Ae/Be discs of \citet[][which are largely absent from the region-based compilation of \citealt{Manara2023DemographicsFormation}]{Stapper2022TheALMA}, and extrapolate their Band 6 ($\approx 1.3$mm) flux measurements to 43~GHz ($\approx 7.0$mm). In the case of 3 Herbig discs, from \citet{Stapper2022TheALMA}, only Band 7 fluxes are available and so we use these instead, but we only use Band 6 fluxes in the case of the \citet{Manara2023DemographicsFormation} sample. We adopted a representative spectral-index range $\alpha = 2.5-3.0$ to account for variation across the population and inaccuracy in current estimations due to a lack of long wavelength data points. Disc sizes were set by the measured $R_{68}$ flux as measured by \citet{Stapper2022TheALMA} and \citep{Hendler2020TheStars} and to estimate brightness at the outer edge of the disc, we spread the extrapolated Band 1 flux over a Gaussian radial profile. We estimated ALMA's sensitivity to this disc emission using the radiometer equation from the ALMA Technical Handbook \citep{Cortes2025ALMAHandbook} via

\begin{equation}
\sigma_{\mathrm{rms}} \;=\; \frac{\mathrm{SEFD}}
{\eta_{Q}\,\sqrt{N(N-1)\,n_{\rm pol}\,\Delta\nu\,t_{\rm int}}},
\qquad
\mathrm{SEFD} \;=\; \frac{2\,k_{\mathrm B}\,T_{\rm sys}}{\eta_{\rm a}\,A_{\rm geom}},
\label{eq:radiometer}
\end{equation}

\noindent and then spread the extrapolated Band 1 flux over a Gaussian radial profile where $\sigma_{\rm rms}$ is the point-source sensitivity, $\mathrm{SEFD}$ the system-equivalent flux density, $\eta_{Q}$ the correlator (quantisation) efficiency, $N$ the number of antennas, $n_{\rm pol}$ the number of polarisations, $\Delta\nu$ the bandwidth, and $t_{\rm int}$ the on-source integration time; furthermore, $k_{\rm B}$ is the Boltzmann constant, $T_{\rm sys}$ the system temperature, $\eta_{\rm a}$ the antenna aperture efficiency, and $A_{\rm geom}$ the geometric collecting area of one antenna. We then adopted the finest synthesised beam achievable in Band 1 ($\theta \approx 0.12''$ at 43 GHz, from the most extended array configuration in the ALMA Technical Handbook), scaled for each source by 1/$\sqrt{\rm sin( elev )}$ to account for the beam elongation at its transit elevation given ALMA's latitude.

\begin{figure}
    \centering
    \includegraphics[width=0.97\linewidth]{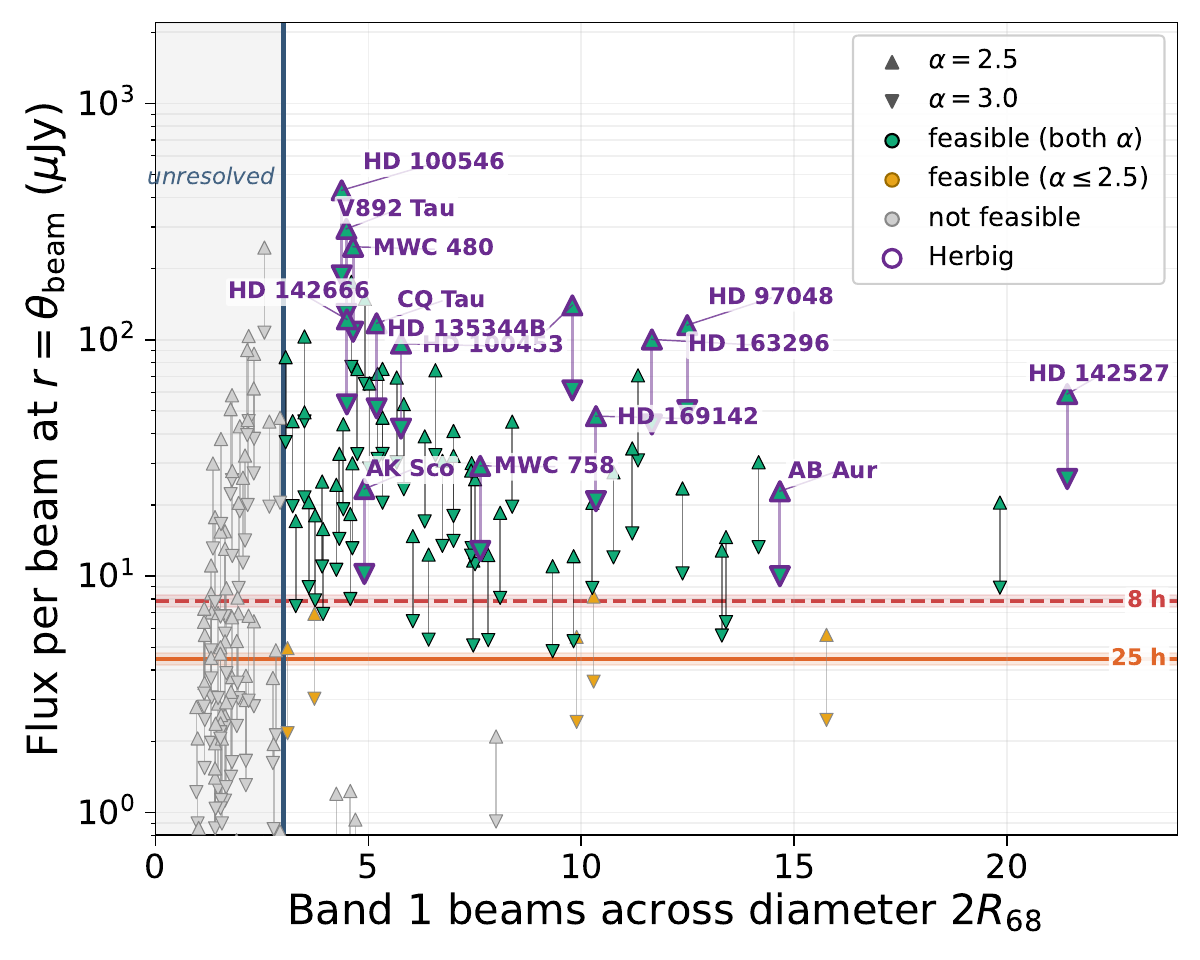}
    \caption{Protoplanetary discs for which ALMA Band 1 is estimated to be capable of resolving the disc and detecting the outer disc flux to investigate the outer disc substructures. }
    \label{fig:feasibility}
\end{figure}

We identified a population of large, bright discs that satisfy both criteria. Of the $\approx$500--600 Class~II discs within 200~pc in the \citet{Manara2023DemographicsFormation} compilation, 17--23 are resolvable and the resolved Herbig discs of \citet{Stapper2022TheALMA} contribute a further 8 sources, giving an order of 25-31 in total. This is a sizable sample of promising targets, and for each the resolution needed to trace individual substructures is reached in $\sim$8--24~h on source with current ALMA capabilities. 
In Figure~\ref{fig:feasibility} we show these results, in which we require that the outer $22\%$ of the flux, taken to be that lying between the effective radius $R_{68}$ \citep{Hendler2020TheStars} and $R_{90}$ (taken as $1.3\,R_{68}$, or a measured value where available), reaches S/N~$\geq5$ per beam within our time limit of $<$24~h on source. We emphasise that this sample is indicative rather than exhaustive, and that the counts increase further if the flux requirement is relaxed or under more favourable assumptions for disc size or $\alpha_{\rm mm}$. However, even under our conservative criteria it establishes that a rich set of discs is already within reach of resolved Band~1 imaging.

In addition to continued investigation with ALMA, the coming decade will see disc science extend further into the radio regime with two transformative next-generation facilities. The ngVLA, with construction potentially beginning in 2026, will aim to provide an order-of-magnitude improvement in sensitivity and spatial resolution at centimetre wavelengths \citep{Murphy2018ScienceRequirements}. In the Southern Hemisphere, construction of the SKA is already well underway; SKA-MID achieved first fringes using two of its 15-m dishes in January 2026. When complete, SKA-MID will also probe the cm wavelength range and is also predicted to be capable of studying dust substructures in discs and their impact on planet formation \citep{Ilee2020ObservingPlanets,Wu2026SubstructuresSKAO} the demographics of disks across different star forming regions \citep{Garufi2026DemographicsSKAO}, and the origin of ionised gas emission from young star and disc systems \citep{Guidi2026IonizedSKAO}. 

The combined wavelength coverage of ALMA, the ngVLA, and SKA-MID will, for the first time, provide a continuous multi-wavelength baseline from sub-millimetre to centimetre wavelengths, enabling spectral energy distribution modelling of dust emission with sufficient leverage to disentangle grain size, composition, and optical depth across resolved disc structures.

\section{Conclusions}

In this paper, we present the first ALMA images of a protoplanetary disc at 6.6~mm using Band~1 receivers. We detected a substructure within the protoplanetary disc, distinguished between the contributions of thermal and non-thermal mechanisms, and we placed constraints on the dust population in the outer disc. Our main findings can be summarised as follows: 

\begin{itemize}
    \item We detected annular substructures in the form of rings and gaps in the dust disc that coincide spatially with substructures identified at shorter wavelengths. We clearly detected the rings at 67 and 100~au.

    \item No molecular line emission was detected from the two transitions we targeted: CS(1--0) and o-H$_2$CO(4$_{1,3}$-4$_{1,4}$).  We estimated that the required integration time to achieve an rms comparable to the peak intensity would be around five times greater that that employed here if we take into account the fact that future observations will utilise 43 antennas. We note that this scaling applies to the array configuration and antenna count of these observations. The minimum number of antennas available for Band~1 in current cycles is 43, against a mean of 33 here; thus, a future observation would reach the same sensitivity in correspondingly less time.
    \item We detected continuum emission from an unresolved point source in the centre of the disc, which contains contributions from both free-free emission and unresolved thermal continuum emission on scales that are smaller than the synthesising beam achieved here ($\approx 20~$au). We encourage future high resolution observations at Band~1 frequencies, with the aim of disentangling these two contributing sources. 
    \item We recovered tentative 6.6~mm emission from the crescent at 55~au at an amplitude that is consistent with an extrapolation from higher frequencies in the image plane, but it has not been established independently of that extrapolation and cannot be identified in the uvplane. If it is indeed real, it would imply pebble-sized grains concentrated in a strong dust trap. 
    \item Spectral index profiles, $\alpha$(R), show an overall increase in the steepness of the spectral slope with distance from the star. Local minima in $\alpha$(R) are found at the positions of annular rings in the dust disc, consistent with a pile-up of large grains at a dust trapping pressure bump.
    \item By fitting the spectral slope of the observed radial brightness profiles at distinct wavelengths, we find that the DSHARP opacity mixtures fits the emission in HD~163296 better than the Ricci opacity mixture. Fits to the dust species with high water content are also good, but for porous grains, the fit worsens.  We found larger grain sizes and a greater surface density, compared to previous studies that solely employed shorter wavelength data.
    \item Band~1 offers a measurement that excludes a top-heavy, drift-dominated grain size distribution, $q=2.5$ is rejected only when the 6.6~mm point is included. 
    \item Finally, we estimate that around 30 discs are ideal targets for future ALMA observations aimed at angularly resolving the disc in Band~1 to search for substructures at mm wavelengths.

\end{itemize}

Taken together, these results confirm ALMA Band~1 as an excellent tool for pebble science in protoplanetary discs. At 6.6~mm, the largest grains can be traced directly, allowing for tighter constraints to be placed on the composition of solids that reside in the planet-building environment.

\bibliography{references}
\bibliographystyle{aa}

\begin{acknowledgements}
The authors would like to thank Enrique Macias and Elena Viscardi for very useful discussions and to Greta Guidi for sharing advice and calibrated data files. We also thank the referee for a thorough review that improved the quality of the paper.
This paper makes use of the following ALMA data: ADS/JAO.ALMA\#2022.A.00035.S. ALMA is a partnership of ESO (representing its member states), NSF (USA) and NINS (Japan), together with NRC (Canada), NSTC and ASIAA (Taiwan), and KASI (Republic of Korea), in cooperation with the Republic of Chile. The Joint ALMA Observatory is operated by ESO, AUI/NRAO and NAOJ.
S.P. acknowledges support from FONDECYT 1231663, ANID--Millennium Science Initiative Program NCN2024\_001 and ANID FIUF137139-USACH. JDI acknowledges support from an STFC Ernest Rutherford Fellowship (ST/W004119/1).
    
\end{acknowledgements}

\appendix

\section{\textsc{gpuvmem} imaging}

Here, we show the grid of images made from the data at different observing wavelengths using different weighting choices when imaging with \textsc{tclean}. We also show the model achieved by \textsc{gpuvmem}.

\begin{figure*}
    \centering
    \includegraphics[width=0.8\linewidth]{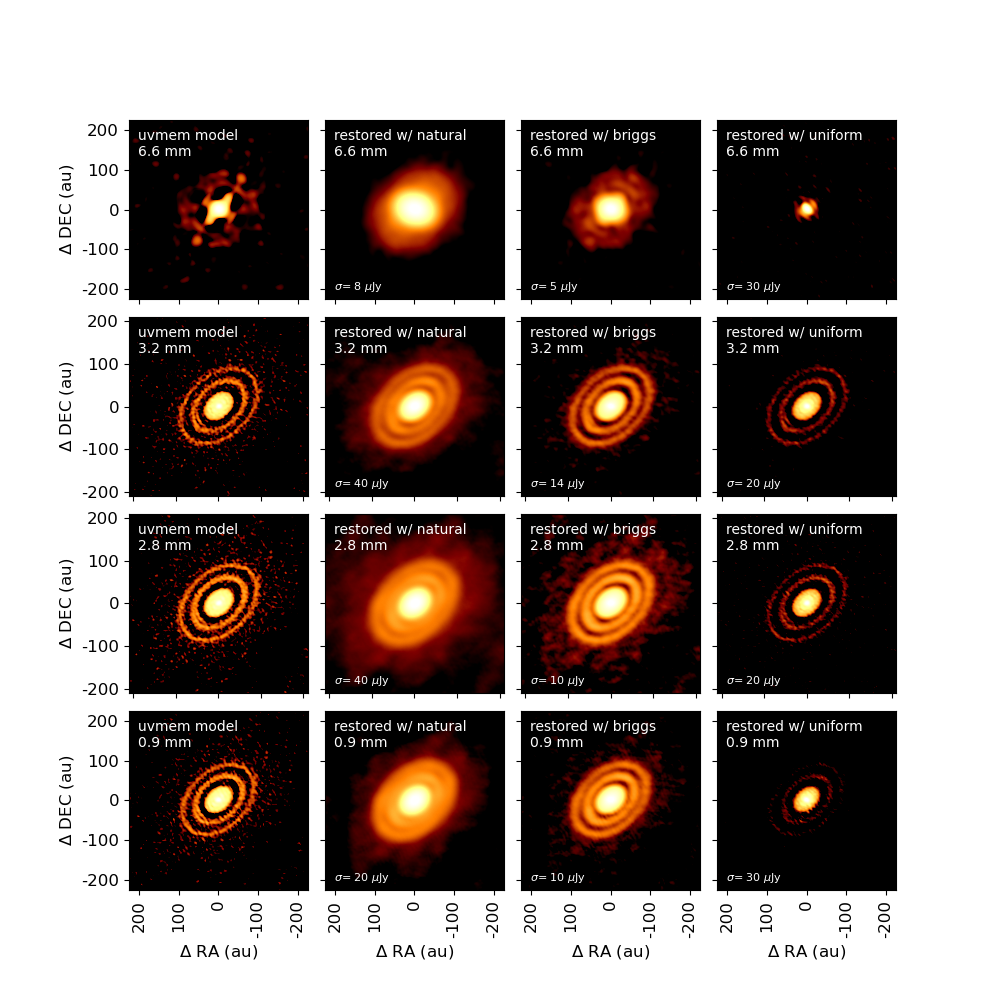}
    \caption{Full gallery of \textsc{gpuvmem} imaging of HD~163296 from the data analysed in this work. The rows  contain images reconstructed at the same observing wavelength. The first column shows the \textsc{gpuvmem} model. The remaining columns show images which restore the model using different weighting regimes, which are, from left to right, natural, briggs with robust=0.5, and uniform weighting. In every case, the \textsc{gpuvmem} hyperparameter for entropy, $\lambda_e$ = 0.0001.}
    \label{fig:gpuvmem_entropy0.0001}
\end{figure*}

\FloatBarrier

\section{Crescent template amplitudes across frequency}
\label{app:crescent_multiband}

To quantify the contribution coming from each band, we repeat the two-round fitting procedure of Section~\ref{sec:multiWav_methods} on reduced datasets in which individual bands are excluded from the likelihood, so that the resulting (Figure~\ref{fig:band1constraints}).

\begin{figure}
\centering
\includegraphics[width=\columnwidth]{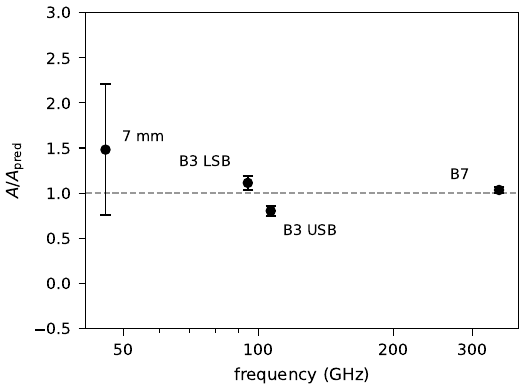}
\caption{Measured crescent template amplitude relative to the amplitude
predicted from the local inter-band spectral index, at 45.5, 94.5, 106.4
and 343.5~GHz. The dashed line marks $A=A_{\rm pred}$: the amplitude of
the feature follows the dust spectral energy distribution across four
independent datasets, synthesised beams and array configurations.}
\label{fig:multiband_amp}
\end{figure}

\section{Spectral index calculated from the uv-plane}
\label{app:frank_alpha}

In a similar vein to how \textsc{gpuvmem} is used to check imaging results, we can also run an independent extraction of the radial intensity profile of each dataset directly from the visibilities.
To achieve this we use the package \textsc{frank} \citep{Jennings2020FRANKENSTEIN:Process}. A grid of \textsc{frank} fits are made by varying the key hyperparameters $\alpha_{\rm frank}$ (not to be confused with the spectral index, $\alpha$ or $\alpha(R)$) and w$_{\rm smooth}$ which influence the S/N threshold and degree of smoothing in the resultant profile. The profiles presented in this work and used in subsequent calculations are achieved using  w$_{\rm smooth}$=0.001 and $\alpha_{\rm frank}$ = 1.2 for the archival datasets, the Band 1 data was fitted using w$_{\rm smooth}$=0.001 and $\alpha_{\rm frank}$ = 1.1.

\begin{figure}
    \centering
    \includegraphics[width=0.98\linewidth]{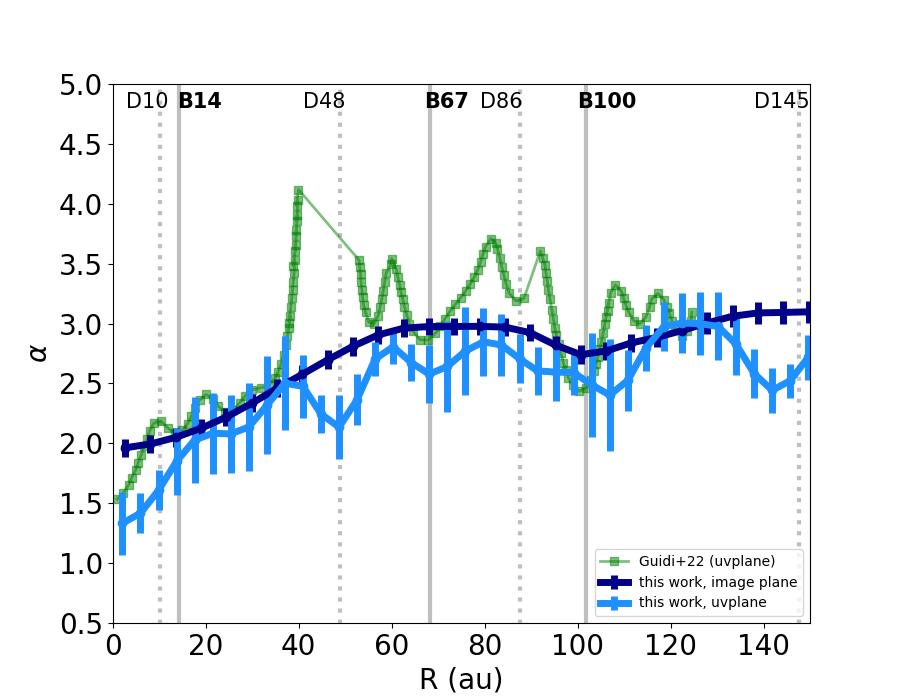}
    \caption{Spectral index radial profile calculated in this work from ALMA observations at Band 7 (0.9~mm) Band 3 (2.8, 3.2~mm) and Band 1 (6.6~mm). Profiles are derived from the image plane and from intensity profiles extracted directly from the visibilities. Also plotted is the result from Guidi et al. (2022).  }
    \label{fig:alpha_prof_app}
\end{figure}

Analyses with \textsc{frank} profiles have been able to reveal narrow substructures undetected in the image plane \citep{Jennings2022SuperresolutionDiscs} as well as very faint features in outer regions \citep{Ilee2022UnveilingObservations}. We apply this method here to make the most of the Band 1 dataset which contains both unresolved substructure and faint emission. The difference between the radial intensity profiles extracted from the image plane and from the uv-plane is illustrated in Figure \ref{fig:alpha_prof_app}, the greatest difference being that uv-plane analysis recovers deeper gaps and rings with higher contrast.

Again we face the issue of varying uv-coverage in the datasets, in particular the Band 7 and Band 3 observations are of higher angular resolution, we wish to avoid introducing spurious features in the $\alpha(R)$ profile that result from dissimilar resolving power, so that we may focus on true physical differences.
To limit the effect of the varying angular resolution amongst the datasets we follow the approach of \citet{Guidi2022DistributionStudy} by truncating the data in uv-distance. This ensures that all datasets cover the same range in deprojected uv-space, in practice this masks the contribution from the longest baselines from the best-resolved datasets. In this case we make a cut from baselines corresponding to 1/2 the common beam width, $\approx 0.1\arcsec$, which corresponds to 2063~k$\lambda$. This cut is comparable to that made by \citep{Guidi2022DistributionStudy} to enable a consistent analysis, of 2100$\pm$100~k$\lambda$. 

The $\alpha(R)$ profile derived from the uv-plane is compared with the image-plane profile in Figure~\ref{fig:alpha_prof_app} of Appendix~\ref{app:frank_alpha}. The two agree in shape but not in level: the uv-plane profile lies systematically below the image-plane one, by a median of $\approx0.34$ across the fitted range and by up to $\approx0.8$ at individual radii. 
There are a number of things to consider that can explain this offset. Firstly, the \textsc{frank} profiles are super-resolved and unconvolved, so the contrast of every ring and gap is higher in the uv-plane profile at every wavelength; because the contrast \textsc{frank} recovers depends on the S/N of the dataset, it is not identical between bands, and the resulting differential contrast maps directly onto $\alpha$. 
Secondly, even after truncation at $2063$~k$\lambda$ the four datasets do not sample the uv-plane identically within that cut, whereas the matched-beam images do so by construction, and the Band~1 data are the sparsest.
Finally, \citet{Viscardi2025DustMeasurements} show that \textsc{frank} profiles develop artefacts where the intensity profile changes abruptly or where the S/N is low, both of which apply to the 6.6~mm data. 
We therefore adopted the image-plane profiles for the dust modelling of Section~\ref{sec:multiWav_methods}, for the reasons already set out there, and we note that the constraint on $q$ is derived from the intensity profiles rather than from $\alpha(R)$, so it does not inherit this offset directly.

To test directly whether the offset in $\alpha(R)$ propagates into the dust constraints, we have repeated the fit of Section~\ref{sec:multiWav_methods} using the uv-plane profiles in place of the image-plane ones. Every other element of the analysis is unchanged: the same four frequencies, opacity mixtures, prior ranges, temperature prior and sampler configuration. Because \textsc{frank} returns no per-radius uncertainty, each uv-plane profile is assigned the same fractional statistical error as its image-plane counterpart, so that the likelihood weighting is identical between the two runs and any difference in the result arises from the shape of the profiles alone.

The preferred grain-size distribution index is unchanged. For both the default and high-water mixtures the lowest $\chi^{2}_{\nu}$ is returned by $q=3.0$, and the high-water mixture remains the best-fitting setup, exactly as in the image plane. The uv-plane fits are, however, considerably poorer in absolute terms: $\chi^{2}_{\nu}$ ranges from 12.3 to 21.0 across the six mixture--$q$ combinations, against 1.18 to 2.23 for the corresponding image-plane fits (Table~\ref{tab:chi2}). 
The discrepancy is not confined to any one band. For the best-fitting setup the median residual is 12.6, 8.0, 14.5 and 21.6 per cent of the intensity at 0.9, 2.8, 3.2 and 6.6~mm respectively, against per-bin uncertainties of 10.5, 5.9, 6.3 and 9.3 per cent, whereas the equivalent image-plane residuals are 2--6 per cent. The two-parameter slab model cannot follow the sharper ring and gap structure of the super-resolved \textsc{frank} profiles, the same property of those profiles that produces the offset in $\alpha(R)$. The retrieved parameters shift accordingly: for the high-water $q=3.0$ model the median $a_{\rm max}$ over the fitted range rises from 0.81 to 2.48~cm and the dust mass from 2.50 to 3.60~M$_{\rm J}$.

A direct consequence is that the uv-plane fits discriminate between values of $q$ far less sharply. Relative to $q=3.0$ of the same mixture, $q=2.5$ is disfavoured at $p=3\times10^{-3}$ (default) and $3\times10^{-5}$ (high water) using the image-plane profiles, but only at $p=0.29$ and $p=0.05$ using the uv-plane ones. This reinforces the choice made in Section~\ref{sec:multiWav_methods}: we base the quantitative dust constraints on the image-plane profiles, and report the uv-plane fit here as a consistency check on the preferred $q$ rather than as an independent measurement.

\section{Spectral index map with mtmfs}
\label{sec:mtmfs}

\begin{figure}
    \centering
    \includegraphics[width=0.95
    \linewidth]{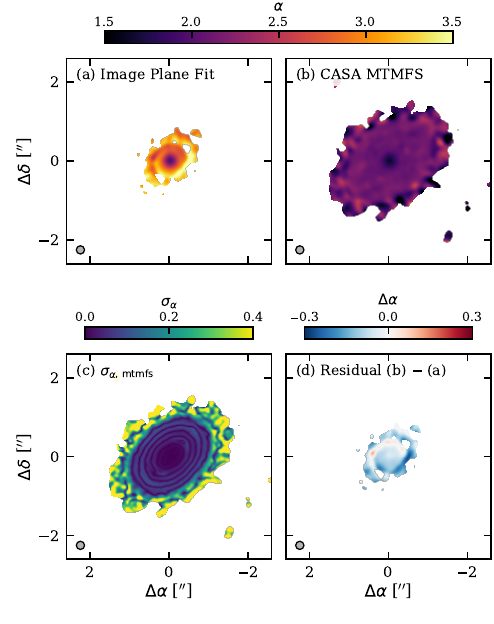}
    \caption{Comparison of the image-plane spectral index with a joint multi-term reconstruction, for the Band~1 plus Band~3 pair (45.5--106.4~GHz). 
    \textbf{(a)} $\alpha$ from the per-pixel power-law fit to the matched-beam images, as in panel (a) of Figure~\ref{fig:alpha_map}. 
    \textbf{(b)} $\alpha$ image written by \textsc{tclean} with the \texttt{mtmfs} deconvolver and \texttt{nterms}~$=2$, from a joint deconvolution of the same visibilities on a common phase centre and with the same $0\farcs21$ circular restoring beam; panels (a) and (b) share a colour scale. 
    \textbf{(c)} The uncertainty on panel (b) reported by \textsc{tclean}. 
    \textbf{(d)} Difference between panel (b) and the value expected for the spectral index of panel (a). }
    \label{fig:mtmfs}
\end{figure}

The spectral index maps in Figure~\ref{fig:alpha_map} are assembled from four separately deconvolved images, in which the pixel-to-pixel noise is correlated on the scale of the restoring beam. To test whether their spatial structure survives a construction that does not share this property, we repeated the measurement with \textsc{tclean}'s multi-term multi-frequency synthesis deconvolver, which fits a joint model to the visibilities of both bands at once on the same pixel grid and with the same restoring beam. 
The comparison is shown in Figure~\ref{fig:mtmfs}; panels (b) and (c) there cover a larger area than panel (a) because the image-plane fit requires a $\geq5\sigma$ detection in every band and is therefore limited by the Band~1 sensitivity. The two maps differ by an offset, because the two quantities are defined differently. Our estimator (as used to create the maps in Figure~\ref{fig:alpha_map}) fits a straight line to $\log I$ against $\log\nu$, whose slope is $\alpha$ by definition (Equation~\ref{eqn:spec_index}). With \texttt{nterms}~$=2$, \textsc{tclean} instead models the specific intensity as a first-order Taylor expansion in frequency, $I(\nu) = \mathrm{tt0} + \mathrm{tt1}\,x$ with $x = (\nu - \nu_0)/\nu_0$, and writes $\mathrm{tt1}/\mathrm{tt0}$ to the \texttt{.alpha} image: the logarithmic slope of that line at the reference frequency $\nu_0$. The two coincide only in the limit of small fractional bandwidth. Over 45.5--106.4~GHz, where $x$ spans $-0.41$ to $+0.38$, they do not. For a spectral index $\alpha$ we computed the intensities that a power law of that index would have at the
observed frequencies, fit the same first-order expansion to them, and take $\mathrm{tt1}/\mathrm{tt0}$. Applied pixel by pixel to the map in panel (a), this predicts values below $\alpha$ by a median of 0.89 for the Band~1 plus Band~3 pair and 0.25 for Band~3 plus Band~7, against measured median differences of 0.97 and 0.31.
Subtracting the expected offset pixel by pixel leaves a median residual of $-0.08$ (panel d), and the pixel-to-pixel correlation between the two maps is 0.77 for the low-frequency pair and 0.85 for the high-frequency pair; both residuals are small compared with the 2.7--3.3 range of $\alpha$ across the disc. We nevertheless retain the image-plane fit for the quantitative analysis, because over these bandwidths it is the estimator that returns the spectral index itself, and because over 45--343~GHz the first-order model predicts a negative intensity at Band~1.

\end{document}